# AI Reliance and Critical Thinking: A Taxonomy of Definitions and Measures

Sahar Babaei[a*], Saeed Nosratabadi[a] and Parisa Omidmand[b]

[a]Jerry S. Rawls College of Business, Texas Tech University, Lubbock, TX, USA; [b]Department of Economics, Texas Tech University, Lubbock, TX, USA

[*]Corresponding author: Sahar Babaei, Jerry S. Rawls College of Business, Texas Tech University, 703 Flint Ave, Lubbock, TX 79409, USA. Email: sababaei@ttu.edu

Saeed Nosratabadi. Email: snosrata@ttu.edu; Parisa Omidmand. Email: Parisa.omidmand@ttu.edu

# Abstract

Relying on generative artificial intelligence (AI) may weaken critical thinking, but studies name, define and measure reliance differently. This systematic review compares these approaches and maps which links between the two have been tested. Searches with no start date, up to August 2026, yielded 69 empirical studies. AI dependence and AI reliance were the most common terms. More than half of the studies gave no definition, and the same terms were defined either as excessive or harmful use or as a neutral extent of reliance. Most studies used self-report; only 15 of 43 questionnaire studies reported their items. The link from AI reliance to critical thinking was tested often but almost always cross-sectionally, while its reverse direction, change over time and proposed explanations were rarely or never tested. The review offers a taxonomy of terms, definitions and measures, an item-level questionnaire inventory and a map of tested and assumed links.

# AI Reliance and Critical Thinking: A Taxonomy of Definitions and Measures

## 1. Introduction

Generative artificial intelligence (AI) tools such as ChatGPT have spread rapidly and are now widely used to search for information, write, solve problems and make decisions. As their use has grown, so has the concern that relying on generative AI may reduce critical thinking, the capacity to analyse, evaluate and draw inferences in order to reach a reasoned judgment (Facione, 1990). Early evidence gives this concern some weight. In one survey, people who reported more confidence in generative AI also reported engaging in less critical thinking (H.-P. Lee et al., 2025). The consequences of relying on AI without checking its output are already visible in practice. In a widely reported case in the United States, lawyers submitted a court filing that cited judicial decisions invented by ChatGPT; they had not verified the citations, and the court sanctioned them (*Mata v. Avianca, Inc.*, 2023).

Research on this concern has grown quickly, but it does not share a common language, and three problems make its studies difficult to compare. First, studies use different terms for AI reliance, such as AI dependence, AI reliance, over-reliance and AI addiction, and the field has no single term that all studies use. Second, the same term is defined in different ways. One study defines AI dependency as excessive reliance on AI (S. Zhang et al., 2024), while another defines AI dependence as the extent to which individuals rely on AI during learning and problem solving (Cui & Zhang, 2026), and some definitions state that reliance replaces the person's own thinking, which is the very outcome the study then examines. Third, AI reliance is measured in different ways. Questionnaires adapted from addiction research sit alongside scales that ask how people read, check or copy AI output, and many studies write their own items without reporting them. Without a shared understanding of what is being named, defined and measured, it is also unclear which relationships between AI reliance and critical thinking have actually been tested and which are only assumed.

Existing reviews address parts of this problem (Table 1). Zhai et al. (2024) reviewed studies of over-reliance on AI dialogue systems and students' cognitive abilities, but did not compare how over-reliance was defined or measured. Noorbehbahani and Oyibo (2026) mapped research on AI over-dependence and cognitive decline across domains and proposed definitions for a set of related terms; these definitions, however, are proposed by the authors rather than drawn from the primary studies, and the review focused on studies that investigated negative effects. In human-computer interaction, reviews have clarified the meaning of over-reliance and appropriate reliance (Eckhardt et al., 2025; Passi & Vorvoreanu, 2022) and classified the designs of experiments on AI reliance (Schaschek et al., 2024), but these reviews concentrate on decision making with AI rather than on cognitive outcomes such as critical thinking. Three recent reviews come closer to critical thinking but examine thinking rather than reliance. C. Li et al. (2026) synthesised studies of how ChatGPT affects university students' critical and creative thinking, Inie et al. (2026) examined how human-computer interaction research on AI defines and measures critical thinking, and Yurt (2026) related the cognitive load of using generative AI to higher-order thinking.

**Table 1. Earlier reviews related to AI reliance and critical thinking**

| Review | Focus | Studies reviewed | How it differs from this review |
| --- | --- | --- | --- |
| Passi and Vorvoreanu (2022) | How over-reliance on AI happens, how it is measured, its consequences and how to reduce it | About 60 papers | Concentrates on decision making with AI, not on cognitive outcomes such as critical thinking |
| Schaschek et al. (2024) | Design choices in experiments on AI reliance | 55 publications | Classifies experimental designs in decision making with AI; does not examine critical thinking |
| Zhai et al. (2024) | Over-reliance on AI dialogue systems and students' cognitive abilities | 14 articles (2017 to 2023) | Does not compare how over-reliance is defined or measured |

| Review | Focus | Studies reviewed | How it differs from this review |
| --- | --- | --- | --- |
| Eckhardt et al. (2025) | Empirical research on reliance on AI advice, from a sociotechnical perspective | 71 articles (to the end of 2023) | Concentrates on decision making with AI advice, not on cognitive outcomes such as critical thinking |
| Noorbehbahani and Oyibo (2026) | AI over-dependence and cognitive decline across domains | 52 studies (2015 to April 2025) | Proposes its own definitions rather than drawing them from the primary studies, and focuses on studies of negative effects |
| C. Li et al. (2026) | Effects of ChatGPT on university students' critical and creative thinking | 67 studies (2022 to 2025) | Synthesises thinking outcomes; does not compare how AI reliance is named, defined or measured |
| Inie et al. (2026) | How human-computer interaction research on AI defines and measures critical thinking | 80 papers | Examines definitions and measures of critical thinking, not of AI reliance |
| Yurt (2026) | Cognitive load and higher-order thinking when students use generative AI | 26 studies (2024 to 2026) | Codes what the AI takes over in a task; does not compare how AI reliance is named, defined or measured |

Note. Studies reviewed are given as reported in each review.

## *1.1 Theoretical framework*

Research on AI reliance and critical thinking draws on several older literatures, often without naming them. This section describes these literatures and then states the view this review takes.

### *1.1.1 Reliance on automation is not new*

Concern about how people rely on machines is older than generative AI. Research on human use of automation distinguished use, an operator's voluntary choice to switch automation on or off, from misuse, over-reliance on automation that can cause monitoring failures or biased decisions, and from disuse, the neglect or underuse of automation (Parasuraman & Riley, 1997). In this tradition, reliance is neither good nor bad in itself. J. D. Lee and See (2004) traced many problems with automation to people not relying on it appropriately. They treated trust as an attitude towards the system and reliance as a behaviour, and argued that trust guides reliance, especially when a system is too complex to understand fully. What matters is calibration, the match between a person's trust and what the system can actually do, because well-calibrated trust lets people rely on a system when it performs well and override it when it does not. Trust that exceeds the system's capabilities can lead to misuse, and trust that falls short of them to disuse (J. D. Lee & See, 2004).

Research on automation also described specific ways in which reliance fails. In research on AI recommendations, complacent behaviour is defined as inadequate monitoring of automated systems that goes with over-trust and over-reliance and can lead people to overlook critical system conditions (Harbarth et al., 2025). Automation bias is the use of automated cues "as a heuristic replacement for vigilant information seeking and processing" (Parasuraman & Manzey, 2010, p. 391). This research also separated what people say from what they do. Harbarth et al. (2025) distinguished the tendency towards complacency, which is usually measured by self-report, from complacent behaviour, and found that the two responded differently to the same system feature. In their experiment with 90 participants, a transparent AI system lowered participants' tendency to hand over workload to the system but increased their actual complacent behaviour.

### *1.1.2 Reliance on AI and appropriate reliance*

Research on human-AI decision making carried these ideas over to AI. In this research, reliance on AI refers to people's behaviour of following or overriding the recommendations or output of AI systems (Schoeffer et al., 2024). The aim is appropriate reliance, which means telling correct from incorrect AI advice and acting on that distinction (Küper & Krämer, 2025), and over-reliance means accepting incorrect AI output (Passi & Vorvoreanu, 2022). How much people rely on AI depends on the person as well as on the system. In an experiment with 250 participants, propensity to trust, affinity for technology interaction and control beliefs predicted trust in AI advice, which in turn affected reliance (Küper & Krämer, 2025).

Two points from this research matter for the present review. First, reliance is distinct from neighbouring constructs. Trust is a belief about a system, and adoption and usage describe whether and how often people use it, but none of them shows whether people defer to the system's output when they perform a task (Abu-ELSamen & Elhajjar, 2026). Second, what people report and what they do can diverge. Self-reported trust and observed reliance do not always align, and researchers increasingly measure reliance as behaviour, for example as the extent to which people move their decisions towards AI advice (Ouyang et al., 2026). A survey of this research found that AI reliance has been assessed with inconsistent measures and that self-report instruments have limitations (Eckhardt et al., 2025).

### *1.1.3 Dependence and the addiction tradition*

A second tradition treats heavy use of technology as a problem behaviour. In addiction research, addiction is defined by recurrent failure to control a behaviour and by its continuation despite significant negative consequences (Goodman, 1990). Several measures of AI dependence come from this tradition. The AI dependence scale of Morales-García et al. (2024) takes its components from the compulsive behaviours and dependencies described in the DSM-5, and many measures of dependence on conversational AI borrow criteria such as withdrawal and tolerance from other forms of addiction (L. Li et al., 2026). L. Li et al. (2026) describe dependence as a pattern that shares indicators with addiction but is less severe and need not meet clinical criteria. They distinguish instrumental dependence, an over-reliance on conversational AI for tasks that may reduce engagement in complex cognitive processes, from emotional dependence, an over-reliance on it for emotional support. Dependence on AI chatbots is related to other technology dependence but is not the same. In a sample of 1,146 adults, it correlated moderately with internet and smartphone dependence, but less strongly than these two correlated with each other (X. Zhang et al., 2026).

The two traditions therefore use similar words for different things. In research on human-AI interaction, reliance is a behaviour that can be appropriate or not, depending on the task and the system. In research on addiction and technology dependence, dependence is a problem pattern, and some definitions already include the harm that a study might want to test, such as reduced engagement in thinking. When a definition builds in excess, or states that reliance replaces the person's own thinking, a negative link with critical thinking is partly true by definition.

### *1.1.4 Critical thinking and how it is measured*

Critical thinking has definitional problems of its own. The Delphi consensus defines it as purposeful, self-regulatory judgment that results in interpretation, analysis, evaluation and inference, and treats it as a combination of cognitive skills and dispositions (Facione, 1990). It can be assessed with standardised tests, with performance tasks, or with self-report measures that capture people's experience of their own thinking (Inie et al., 2026). Research on AI relies heavily on self-report. In a review of 80 human-computer interaction papers that study critical thinking with or about AI, only 23 defined critical thinking, 61% assessed it by self-report, often with fewer than five items, and some studies measured a disposition but drew conclusions about skills (Inie et al., 2026). Studies of generative AI in higher education show a similar pattern. Most of them measured higher-order thinking by self-report or by rating work produced while the AI was still available, and only one assessed thinking after the tool had been withdrawn (Yurt, 2026). Self-report is a particular problem here, because using AI to solve tasks has been linked to overconfidence about one's own performance (Inie et al., 2026).

### *1.1.5 Proposed explanations*

Studies of AI reliance and critical thinking offer several explanations for why reliance might weaken critical thinking. Automation bias is the most direct, because using automated output as a shortcut that replaces one's own search for and processing of information (Parasuraman & Manzey, 2010) means accepting the output without checking it, which is the opposite of critical evaluation. A second explanation is cognitive offloading, using an external tool to reduce the mental demand of a task (Risko & Gilbert, 2016). Gerlich (2025), for example, found that more frequent use of AI tools went with lower critical thinking and that greater cognitive offloading carried this association. Offloading, however, is an act that reliance may involve rather than reliance itself, and its effect may depend on what is offloaded. In a review of generative AI in higher education, the three studies in which lower cognitive load went with poorer thinking were all studies in which the tool was positioned to do the thinking that the task was meant to exercise (Yurt, 2026). A third group of explanations concerns how people monitor their own thinking, such as metacognitive laziness (Sabqat et al., 2025) or epistemic laziness and metacognitive weakness (Yurt & Kuşci, 2026).

Noorbehbahani and Oyibo (2026) arrange several of these concepts into a sequence, from automation bias as a tendency towards uncritical acceptance, through repeated offloading and metacognitive laziness, to a pattern of over-reliance and, in its most harmful form, over-dependence and deskilling. Such sequences are plausible, but they remain hypotheses. Whether reliance on AI weakens critical thinking through any of these routes, and whether the direction also runs the other way, from weaker critical thinking to more reliance, can only be shown by studies that measure the proposed explanations and follow people over time.

#### *1.1.6 The view this review takes*

This review follows the first tradition, which we call the calibration view. It uses AI reliance as a neutral term for the extent and way in which a person relies on AI to carry out tasks, and over-reliance for reliance that exceeds what the task and the person's own goals justify. On this view, how much a person relies on AI is a separate question from whether that reliance suits the task, and reliance can be high and appropriate at the same time, for example when a person relies on AI for routine language editing while doing the analysis personally. The view shapes how the review codes the studies in three ways. First, definitions are coded by whether they include excess or harm, so that definitions with the outcome built in can be identified. Second, frequency of AI use is coded separately from reliance, because frequent use can be careful and selective, and related concepts such as cognitive offloading are treated as related to AI reliance rather than as identical to it (Abu-ELSamen & Elhajjar, 2026). Third, links between AI reliance and critical thinking are not assumed to be negative. Studies that found no harm or a benefit are kept, and each link is classified by whether it has been tested.

### ***1.2 Research gaps***

Together, these strands point to three gaps. First, the two traditions described in Sections 1.1.2 and 1.1.3 meet in studies of AI reliance and critical thinking, but no review has examined which terms and definitions these studies use, or whether their definitions build in the outcome they test. The review that comes closest proposes its own definitions rather than drawing them from the primary studies (Noorbehbahani & Oyibo, 2026). Second, the measures of AI reliance used in this literature have not been compared. Research on AI-assisted decisions has measured reliance inconsistently (Eckhardt et al., 2025), and human-computer interaction research on AI rarely defines critical thinking and mostly measures it by self-report (Inie et al., 2026), but no review has examined how studies of critical thinking measure AI reliance, or what their questionnaire items ask. Third, it is unclear which links between AI reliance and critical thinking have actually been tested and which are only assumed, including the direction of the link, change over time and the explanations described in Section 1.1.5. To our knowledge, no review has systematically compared how AI reliance is named, defined and measured in studies that examine critical thinking, or mapped which links between the two have been tested.

### *1.3 Objectives and research questions*

This review addresses these gaps. We use AI reliance as the general term in the sense set out in Section 1.1.6, and over-reliance for its excessive form. We ask three research questions.

RQ1: Which terms and definitions are used for AI reliance in studies that examine critical thinking?

RQ2: How is AI reliance measured in these studies?

RQ3: Which links between AI reliance and critical thinking have been examined, and which remain assumed?

To answer these questions, we systematically reviewed empirical studies, identified through searches of nine databases and the reference lists of the studies found, and coded each study's terminology, definition, measurement and the links it examined.

The review makes three contributions. First, it provides a taxonomy of the terms, definitions and measures used for AI reliance. It shows that AI dependence and AI reliance are the most common terms, that definitions fall into three categories (those that include excess or harm, those that are neutral or two-sided, and a mixed form), and that AI reliance is measured in six different ways. Second, it provides an item-level inventory of the questionnaires used to measure AI reliance, which groups items with the same content across studies and shows that only 15 of 43 questionnaire studies report their items. This inventory offers a starting point for shared measurement. Third, it maps which links between AI reliance and critical thinking have been tested and which remain assumed. This map separates the one link that has been tested repeatedly, from AI reliance to critical thinking, from links that have been tested only rarely, such as the link from AI reliance to behavioural or performance outcomes and the reverse link from critical thinking to AI reliance. In doing so, the review connects research on AI reliance and critical thinking with the concept of appropriate reliance developed in human-computer interaction, and sets out a research agenda.

The remainder of the paper is organised as follows. Section 2 describes the method of the review. Section 3 reports the results, and Section 4 discusses their implications for theory and measurement. Section 5 sets out directions for future research, the limitations of the review and its practical implications, and Section 6 concludes.

## 2. Method

We conducted a systematic review and report it following the PRISMA 2020 statement (Page et al., 2021). Because the aim was to compare how AI reliance is named, defined and measured, and to map which links between AI reliance and critical thinking have been examined, we synthesised the studies descriptively rather than statistically.

### *2.1 Literature search*

We searched nine databases that together cover psychology, education, computing and business, as well as grey literature. The databases were Scopus, Web of Science, PsycINFO (via EBSCO), APA PsycArticles, ERIC, IEEE Xplore, ProQuest Central, ProQuest Dissertations and Theses, and SSRN. The search combined three groups of terms with AND. The first group covered AI, with terms such as "artificial intelligence", "generative AI", "ChatGPT", "large language model" and "chatbot". The second covered reliance, with terms such as "dependence", "dependency", "reliance", "over-reliance" and "over-dependence". The third covered critical thinking and related forms of higher-order thinking, with terms such as "critical thinking", "higher-order thinking", "analytical thinking", "reflective thinking" and "independent thinking". Terms within each group were combined with OR, and wildcard syntax was adjusted to each database. Appendix B (Table B1) lists all search terms. Searches covered titles, abstracts and keywords where the database allowed it. ProQuest Central and ProQuest Dissertations and Theses were searched on 16 August 2026, and all other databases on 15 August 2026. No date limit was set, so the searches covered all records available up to the search dates. We included grey literature, such as theses, preprints and conference papers, because research on generative AI is recent and much of it has not yet appeared in journals. We also screened the reference lists of the reviewed studies for further eligible studies.

The searches returned 1,793 records, of which 832 came from Scopus, 430 from Web of Science, 131 from SSRN, 124 from ProQuest Central, 113 from IEEE Xplore, 102 from ERIC, 40 from PsycINFO, 20 from ProQuest Dissertations and Theses, and 1 from APA PsycArticles (Figure 1).

### *2.2 Eligibility criteria*

We adapted the eligibility criteria in Table 2 from Noorbehbahani and Oyibo (2026), whose review of AI over-dependence and cognitive decline is the closest prior review to ours. We made two changes to the original criteria. First, we did not limit the publication period, so that the most recent work, published up to 2026, was included. Second, we kept studies that found no harm or a benefit of AI reliance. Excluding them would have built the assumption of harm into the evidence before it was examined.

A study was eligible if it was written in English with the full text available, collected data from human participants, focused explicitly on reliance on AI, and measured at least one cognitive domain. Reliance on AI included dependence, over-reliance, excessive use, cognitive offloading, automation bias and deskilling. The cognitive domains were critical thinking, reasoning, problem solving, judgment or decision making, memory, metacognition and cognitive load. We excluded studies that used AI to detect cognitive decline, studies of AI-related mental health disorders, and studies that evaluated the technical performance of AI without assessing human cognition.

We also set rules for applying the criteria consistently. AI reliance had to be named in the study's aims, title or hypotheses and had to be defined or measured; a passing mention did not qualify. AI reliance could be measured by questionnaire, identified as an interview theme or manipulated in an experiment. A cognitive domain counted when it was measured or coded in the study's own data, including self-reported or perceived effects, but not when it was only discussed in the introduction or discussion. Motivation, self-efficacy, attitudes, grades and frequency of AI use did not count as cognitive domains. Reviews, conceptual papers and position papers did not meet the human participants criterion.

**Table 2. Eligibility criteria**

| Criterion | Included if |
| --- | --- |
| Language and access | Written in English, with the full text available |
| Participants | Original data from human participants; reviews, conceptual and position papers excluded |
| Focus | Reliance on AI (including dependence, over-reliance, excessive use, cognitive offloading, automation bias or deskilling) named in the aims, title or hypotheses and defined or measured |
| Cognitive domain | At least one of critical thinking, reasoning, problem solving, judgment or decision making, memory, metacognition or cognitive load, measured or coded in the study's own data |
| Exclusions | AI used to detect cognitive decline; AI-related mental health disorders; technical performance of AI without assessment of human cognition |

### ***2.3 Screening and selection***

After 982 duplicates were removed, 811 records were screened on title and abstract, and 402 were excluded. Two of the authors independently screened a random sample of 250 records (31%). They agreed on 95.2% of these records (Cohen's kappa = 0.83), and disagreements were resolved through discussion. The same two authors then screened the remaining 561 records. Of the 409 reports sought for retrieval, 21 could not be retrieved and 1 duplicated another report. Three further reports were identified from the reference lists of the reviewed studies, so 390 reports were assessed in full text.

In full-text screening, each report judged eligible was checked against its full text, and reports judged ineligible were excluded on the basis of their abstract and methods. In total, 321 reports were excluded. Of these, 207 were excluded because AI reliance was neither a defined nor a measured focus, 83 because they had no human participants, 30 because no cognitive domain was measured, and 1 because it was a correction notice. Sixty-nine studies met all criteria and form the evidence set (Figure 1).

**Figure 1. PRISMA 2020 flow diagram of study identification and selection**

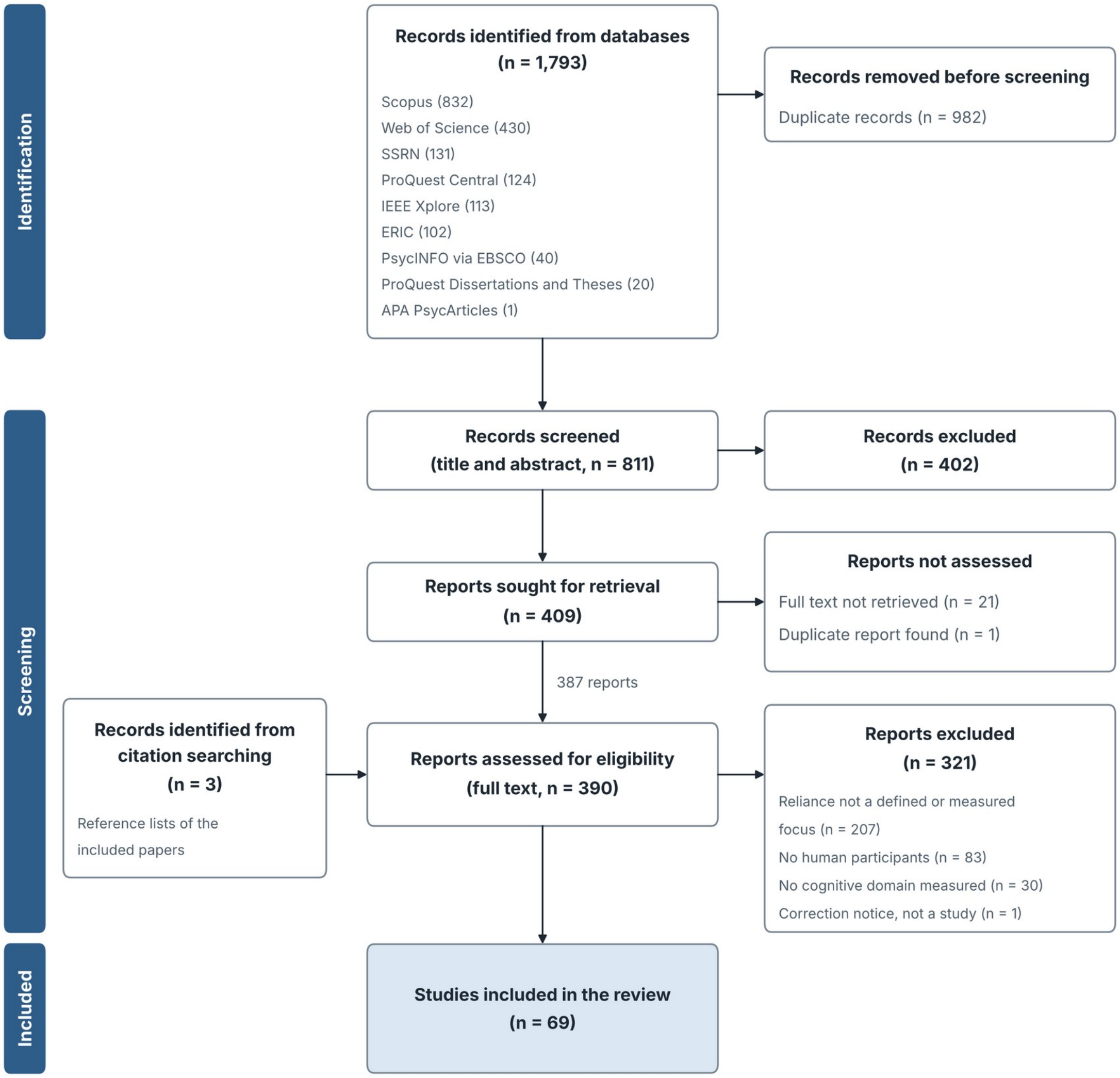

Although the searches had no start date, all 69 studies were published between 2024 and 2026, with 7 in 2024, 30 in 2025 and 32 in 2026. Most sampled students (56 of 69). The other 13 sampled working adults, teachers, lecturers or online participants (Farhat, 2026; Frater & Mushininga, 2025; Gerlich, 2025; G. He et al., 2024; Jain et al., 2026; Jeon et al., 2025; Ndabeni & Matiso, 2025; Olugboyega et al., 2026; Sebastian et al., 2026; Wijaya et al., 2024; Yavich, 2025; D. Zhang et al., 2025; M. Zhang et al., 2026). Most are cross-sectional surveys. Ten studies include an intervention or experimental manipulation, ten analyse qualitative themes, and six record behaviour from tasks or logs. Two studies report the same sample of 469 mathematics teachers (Wijaya et al., 2024; D. Zhang et al., 2025); we kept both as separate publications but counted the sample once whenever studies were tallied. One study is a data article that reports no analysis (Viet et al., 2026); it contributes to the counts of terms, definitions and measures but not to the map of links. Appendix C (Table C1) lists the 69 studies with their participants, sample size, design and measures.

## *2.4 Coding*

Two of the authors coded all 69 studies using a coding sheet and a written rulebook with decision rules and worked examples. Each study was coded on its terminology, its definition of AI reliance, how it measured AI reliance, how it measured critical thinking and related thinking skills, the links it examined, and its characteristics.

For terminology, we recorded the term or terms the study used for AI reliance. A term was counted only when it named one of the study's main constructs (a predictor, an outcome, a mediator, a moderator, the target of an intervention, or the central theme of a qualitative study). A term used only in passing, for example in the literature review, was not counted.

For definitions, we recorded whether the study gave an explicit definition of AI reliance, its wording and the source it cited, and assigned it to one of three categories. A definition was coded as excess or harm included when the definition itself says that AI use is excessive or compulsive or that it replaces the person's own thinking, as neutral or two-sided when it describes how much or in what way a person relies on AI without saying that this is harmful, and as mixed when the study defines neutral reliance and harmful dependency separately. Studies that defined only a related concept, or that cited only an earlier operationalisation, were coded as giving no definition of AI reliance. Every definition was checked against the full text.

For the measurement of AI reliance, we assigned each study to one of six categories. These were a multi-item self-report scale; single or custom self-report items; frequency of use; a behavioural record, such as task logs, screen recordings or eye tracking; an experimental manipulation or instruction; and qualitative themes. For questionnaires, we also recorded the instrument and its origin, the number of items, whether the study reported all of its items, some example items or none, and the content of the reported items. Information was sought in the article and its appendices; supplementary files published separately were not checked.

For the measurement of critical thinking and related thinking skills, we used six categories. These were a self-report scale; a perceived-effect item or open-ended answer; a self-reported measure of another thinking skill, such as cognitive load, metacognition, mental effort or problem-solving appraisal; task performance or behaviour; a performance test or rubric; and qualitative themes.

For the links examined, we recorded each relationship the study examined. The categories were AI reliance to critical thinking or problem solving tested statistically; frequency of AI use to critical thinking; perceived or descriptive effects; qualitative themes; AI reliance to other self-reported thinking skills; AI reliance to behavioural or performance outcomes; predictors of AI reliance; critical thinking as a predictor of AI reliance; variables that carry the link (mediators) or change its strength (moderators); interventions or manipulations; and whether the outcome was measured before and after an intervention. Finally, we recorded each study's sample, sample size and design.

Although we recorded whether each tested association was negative, null or positive, this review does not synthesise the direction or size of effects. Its purpose is to map which links have been examined and how.

### *2.5 Coding reliability*

Two of the authors coded all 69 studies independently and compared their codes.

### *2.6 Synthesis*

We synthesised the coded data descriptively, using counts and cross-tabulations, and built the taxonomy from the codes. For terminology, we counted the studies in which each term named a main construct. For definitions, we counted the studies in each category and compared the sources the definitions cited. For measurement, we cross-tabulated how AI reliance and critical thinking and related thinking skills were measured, compared the questionnaires and their origins, and merged reported items with the same content into item groups (Appendix A). For the links, we counted the studies that examined each relationship and recorded their designs. We then classified each link in the construct map as tested repeatedly (ten or more studies), tested rarely (one to nine studies) or not tested (no study). When two reports shared a sample, the sample was counted once.

## 3. Results

### *3.1 Terminology used for AI reliance (RQ1)*

Studies of AI reliance do not use consistent terminology. The same idea is studied under different names, such as AI dependence, AI reliance, over-reliance and AI addiction. Before analysing definitions and measures, we therefore identified which terms the 69 reviewed studies use for AI reliance. A term was counted for a study only when it named one of the study's main constructs (a predictor, an outcome, a mediator, a moderator, the target of an intervention, or the central theme of a qualitative study). A term that appeared only in passing, for example in the literature review or the reference list, was not counted.

**Table 3. Terms used for AI reliance as a main construct in the 69 reviewed studies**

| Term | Studies | Number of studies |
| --- | --- | --- |
| AI dependence or dependency | Acosta-Enriquez et al. (2025); Alshehri et al. (2025); Angelo et al. (2025); Balalojanan et al. (2026); Caling et al. (2025); Cansino et al. (2026); Capinding and Dumayas (2024); Chandra and Effendi (2026); Cui and Zhang (2026); Fernando et al. (2025); Frater and Mushininga (2025); Goh et al. (2025); Hajihasankhansary and Gilanlioglu (2025); Y. He et al. (2025); Jannah et al. (2026); Kurniawan and Hendratno (2025); Liu et al. (2026); Octaberlina et al. (2024); Revesai (2025); Sebastian et al. (2026); Sivapragasam et al. (2026); J. Tian and Zhang (2025); J. Tian and Zhang (2026); Vereau Amaya et al. (2025); Viet et al. (2026); Wang et al. (2026); Wijaya et al. (2024); Yavich (2025); Yu and Peng (2025); D. Zhang et al. (2025); H. Zhang and Jiang (2026); M. Zhang et al. (2026); S. Zhang et al. (2024) | 33 |
| AI reliance | Al Kaabi (2025); Amanda and Sutedja (2025); Ayasrah et al. (2026); Bani Hani et al. (2026); Budiyono et al. (2025); Cansino et al. (2026); Çela et al. (2024); Elshafey (2025); Elzeky et al. (2026); Hajihasankhansary and Gilanlioglu (2025); G. He et al. (2024); Hossain (2026); Hou et al. (2025); Hou et al. (2026); Huang and Wu (2025); Jayasuriya et al. (2025); Jeon et al. (2025); Lin (2026); Ndabeni and Matiso (2025); Olugboyega et al. (2026); Sabqat et al. (2025); Sqalli (2025); X. Zhang and Zhang (2026) | 23 |
| AI use (how often or in what way AI is used) | Alshehri et al. (2025); Arce (2026); Choudhuri et al. (2026); Fan et al. (2026); Gerlich (2025); Gunathilake et al. (2026); Haider (2026); Jain et al. (2026); LeBane (2026); Si et al. (2026); S. Tian et al. (2025); Yurt and Kuşci (2026) | 12 |
| Over-reliance or excessive reliance | Abubakar et al. (2025); Farhat (2026); Jeon et al. (2025); Pachava et al. (2026); Szmyd and Mitera (2024) | 5 |
| AI addiction or problematic AI use | Revesai (2025); S. Zhang et al. (2024) | 2 |

Note. A study is listed under a term when the term names one of its main constructs. Six studies have more than one of these terms among their main constructs, so the numbers sum to more than 69.

Table 3 shows that AI dependence is the most common term, naming a main construct in 33 of the 69 studies, followed by AI reliance in 23 studies and over-reliance or excessive reliance in 5. Two studies frame AI reliance as AI addiction or problematic AI use (Revesai, 2025; S. Zhang et al., 2024). In 12 studies the main construct is AI use itself, measured as how often or in what way people use AI, and these studies treat AI use as their measure of AI reliance. Six studies combine two or more of these terms among their main constructs; for example, two studies examine AI reliance and AI dependence side by side (Cansino et al., 2026; Hajihasankhansary & Gilanlioglu, 2025), and one examines both over-reliance and appropriate reliance (Jeon et al., 2025). Automation bias, which is widely discussed in research on reliance on automated systems, is not a main construct in any of the 69 studies.

### *3.2 Definitions of AI reliance (RQ1)*

AI reliance is also defined in different ways. Of the 69 reviewed studies, 28 give an explicit definition of AI reliance, AI dependence, over-reliance or types of AI use, and 41 give no definition of AI reliance.

We sorted the 28 definitions into three categories based on what each definition says.

1. **Excess or harm included (14 studies).** The definition itself says that the use of AI is excessive or compulsive, or that it replaces the person's own thinking.
2. **Neutral or two-sided (13 studies).** The definition describes how much, or in what way, a person relies on AI without saying that this is harmful. Some describe both helpful and harmful types of use.
3. **Mixed (1 study).** The study defines neutral reliance and harmful dependency separately.

Table 4 lists every definition by category.

**Table 4. Definitions of AI reliance in the reviewed studies**

| Category | Study | Term defined | Definition (exact wording) | Source the study cites |
| --- | --- | --- | --- | --- |
| Excess or harm included | Goh et al. (2025) | Generative AI dependency | "This research adopts a refined conceptualization of generative AI dependency that draws from established frameworks consisting of salience, compulsive use, negative consequences, and withdrawal" (p. 2) | Goodman (1990); Chen (2015, as cited in Goh et al., 2025) |
| Excess or harm included | Acosta-Enriquez et al. (2025) | Dependence on AI | "Dependence on artificial intelligence, characterized by compulsive and excessive reliance on AI tools for academic tasks" (p. 2) | A source we could not locate |

| Category | Study | Term defined | Definition (exact wording) | Source the study cites |
| --- | --- | --- | --- | --- |
| Excess or harm included | Abubakar et al. (2025) | Over-reliance | "*Over-reliance* refers to excessive dependence on AI tools where students substitute independent thinking, problem-solving, and academic effort with automated responses, leading to diminish [*sic*] cognitive engagement" (p. 1) | None given |
| Excess or harm included | Farhat (2026) | Dependence on technology | "Dependence on technology is characterized by excessive use or psychological reliance on specific digital tools, leading to significant impacts on behavior, well-being, and daily functioning" (p. 2) | Marriott and Pitardi (2024) |
| Excess or harm included | H. Zhang and Jiang (2026) | AI dependency | "AI Dependency is defined as a composite state of compulsive use, substitutive reliance, and situational incapacity" (Section 2.2, para. 1) | Morales-García et al. (2024) |
| Excess or harm included | Angelo et al. (2025) | Generative AI dependency | "Generative AI dependency is defined as an over-reliance on AI technologies and applications through various aspects, including academic work, daily habits, and social interactions" (p. 149) | Numbered citation |
| Excess or harm included | Ayasrah et al. (2026) | AI-mediated learning difficulties | "EF-BLD refers to AI-mediated executive-control learning difficulties, operationalized as self-reported maladaptive reliance behaviors and perceived reductions in effortful monitoring/verification during AI-supported learning" (p. 1) | None given |
| Excess or harm included | Pachava et al. (2026) | Over-reliance | "'Over-reliance' is operationally defined as the use of LLMs in ways that replace essential cognitive learning processes—such as critical thinking, synthesis, problem-solving, and reflective engagement—rather than supporting them" (p. 215) | None given |
| Excess or harm included | J. Tian and Zhang (2026) | AI dependency | "AI dependency refers to a psychological and behavioral tendency to rely on AI tools for judgment and problem solving, such that cognitive and decision-making responsibilities are routinely delegated to the system and self-initiated evaluation is reduced" (p. 3) | Hoff and Bashir (2015), for a related sentence |
| Excess or harm included | Vereau Amaya et al. (2025) | AI reliance; AI dependence | AI reliance: "The extent to which students report using generative AI to substitute (rather than support) core cognitive operations" (p. 122). AI dependence: "The extent to which students substitute core cognitive operations with generative AI (e.g., drafting answers rather than planning, monitoring, or verifying)" (p. 123) | Jose et al. (2025) |
| Excess or harm included | D. Zhang et al. (2025) | AI dependency | "AI dependency, defined as an excessive reliance on AI" (p. 2) | Numbered citation |

| Category | Study | Term defined | Definition (exact wording) | Source the study cites |
| --- | --- | --- | --- | --- |
| Excess or harm included | S. Zhang et al. (2024) | AI dependency | "We define AI dependency as an excessive reliance on AI technologies and applications across various aspects of life, including academic studies, daily routines, and social interactions" (p. 3) | None given (the authors' own definition) |
| Excess or harm included | Revesai (2025) | Dependency | "Dependency, as conceptualized in this study, refers to a pattern of increased reliance on generative AI tools that may lead to habitual use and difficulties in completing academic tasks without technological assistance" (p. 2); it "does not necessarily involve the severe psychological distress or functional impairment associated with clinical disorders" (p. 2) | None given |
| Excess or harm included | Huang and Wu (2025) | GenAI reliance | "GenAI reliance refers to students' excessive dependency on content generated by GenAI tools for learning purposes, and this could result in a decrease in independent thinking and creativity" (p. 2) | S. Zhang et al. (2024) |
| Neutral or two-sided | Hou et al. (2026) | Reliance | "Reliance, in the human-AI problem-solving context, refers to the behavioral patterns of how humans interact with AI systems" (p. 3) | Bansal et al. (2021) |
| Neutral or two-sided | Hou et al. (2025) | Reliance behaviours | "Reliance behaviours in human-AI collaboration refer to different ways and the extent to which people use or depend on AI outputs" (p. 1921) | None given |
| Neutral or two-sided | Cui and Zhang (2026) | AI dependence | "AI dependence refers to the extent to which individuals rely on artificial intelligence systems during learning and problem-solving processes" (p. 2). "In this study, AI dependence primarily reflects patterns of engagement with AI tools, encompassing both functional dependence and emotional dependence" (p. 2) | Robayo-Pinzon et al. (2025) |
| Neutral or two-sided | Fernando et al. (2025) | AI dependency | "Artificial Intelligence (AI) dependency refers to the increasing reliance on AI tools to perform academic tasks that traditionally require human cognitive effort" (p. 299) | None given |
| Neutral or two-sided | G. He et al. (2024) | Appropriate reliance | "Human decision makers need to identify when they should rely on AI systems and when they are better off relying on themselves. Such a reliance pattern has been defined as *appropriate reliance*" (p. 98) | Numbered citations |
| Neutral or two-sided | Liu et al. (2026) | GenAI dependence | "GenAI dependence is not treated as a clinical form of addiction, but as a continuum of reliance on generative AI tools in academic and research-related tasks" (p. 2) | None given |

| Category | Study | Term defined | Definition (exact wording) | Source the study cites |
| --- | --- | --- | --- | --- |
| Neutral or two-sided | Elzeky et al. (2026) | Reliance on ChatGPT | "ROC [reliance on ChatGPT] refers to the extent to which students psychologically and functionally depend on the tool to complete academic tasks" (p. 2). "Importantly, reliance reflects not merely frequency of use but the degree to which ChatGPT becomes central to students' learning processes and decision-making" (p. 2) | Numbered citation, for the second sentence |
| Neutral or two-sided | Jannah et al. (2026) | AI dependency | "AI dependency refers to the extent to which students rely on AI tools to support cognitive processes involved in academic writing, such as idea generation, language formulation, and content organization" (p. 2) | None given |
| Neutral or two-sided | M. Zhang et al. (2026) | Dependence | "Dependence refers to users' behavioral tendency to adopt or follow GAI recommendations in specific task contexts" (p. 4) | Küper et al. (2025) |
| Neutral or two-sided | Wijaya et al. (2024) | AI dependency | "AI dependency is described as the extent to which teachers rely on AI technologies for teaching and administrative tasks" (p. 2) | None given |
| Neutral or two-sided | Lin (2026) | AI reliance | "AI reliance refers to the extent to which a person relies on artificial intelligence (AI) systems or recommendations in decision-making or task completion" (p. 160) | Schoeffer et al. (2024) |
| Neutral or two-sided | Hossain (2026) | LLM reliance | "The characteristic manner in which a writer engages large language models during academic writing, distinguished by two dimensions: the *locus of cognitive control* . . . and the *degree of critical evaluation* applied to AI-generated outputs prior to incorporation" (Section 4.3.1, para. 1). "This definition distinguishes reliance *type*, a qualitative orientation, from reliance *intensity*, which refers to the breadth and frequency of engagement" (Section 4.3.1, para. 1) | None given |
| Neutral or two-sided | Arce (2026) | Types of AI use | "A clear distinction between scaffolded use, which supports independent reasoning, and crutch-based use, which bypasses it" (p. 758) | Wang et al. (2024, as cited in Arce, 2026); dated 2025 in Arce's reference list |
| Mixed | Cansino et al. (2026) | AI reliance; emerging dependency | "AI reliance refers to the routine and purposeful use of generative AI to support academic or clinical learning" (Introduction, para. 3). "Emerging dependency refers to learners' perceived difficulty initiating, sustaining, reasoning through, or completing tasks independently after AI has become embedded in their learning routines" (Introduction, para. 3) | Khakpaki (2025); Revesai (2025) |

Note. Definitions are quoted from each study, with the page number, or with the section and paragraph for articles that have no page numbers. Text in square brackets was added by us; italics are as in the original. Studies not listed give no definition.

Table 4 shows three patterns. First, the same word is defined in opposite ways. AI dependence is defined as excessive or compulsive in some studies (Acosta-Enriquez et al., 2025; D. Zhang et al., 2025; S. Zhang et al., 2024) and as a neutral extent of reliance in others (Cui & Zhang, 2026; Liu et al., 2026; Wijaya et al., 2024). Second, the two categories tend to draw on different sources. Neutral definitions that cite a source draw on research on how people work with AI systems (Bansal et al., 2021; Küper et al., 2025; Schoeffer et al., 2024) or on education research (Robayo-Pinzon et al., 2025), while several definitions with excess included draw on research on addiction and technology dependence (Chen, 2015, as cited in Goh et al., 2025; Goodman, 1990; Morales-García et al., 2024). Third, some definitions are copied from one study to the next. The wording of S. Zhang et al. (2024) is repeated almost word for word by Angelo et al. (2025). Huang and Wu (2025) also cite S. Zhang et al. (2024), but for a definition that does not appear in that article.

Figure 2 summarises these two results. Panel A shows how many studies use each term for AI reliance as a main construct, and Panel B shows how many studies give each type of definition. Together, they show that the most common terms are also the ones whose definitions vary most, and that most studies do not define AI reliance at all.

**Figure 2. Terms used for AI reliance as a main construct (A) and type of definition given (B) in the 69 reviewed studies.**

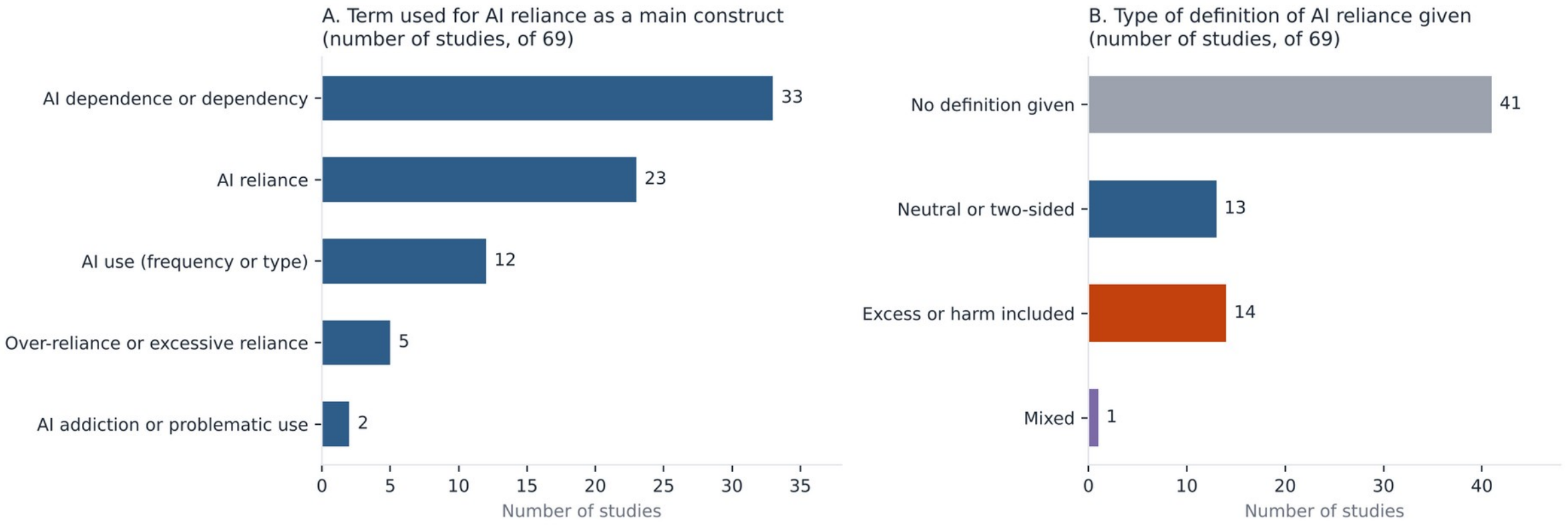

In five studies the definition already contains an outcome that the study goes on to examine, because it says that AI reliance replaces or reduces the person's own thinking (Abubakar et al., 2025; Ayasrah et al., 2026; Pachava et al., 2026; J. Tian & Zhang, 2026; Vereau Amaya et al., 2025). In one of them the items used to measure over-reliance also include reduced critical thinking, while the outcome is negative learning consequences (Abubakar et al., 2025). In these studies AI reliance and its expected consequence are partly the same thing by definition.

### *3.3 Measurement of AI reliance (RQ2)*

AI reliance was measured in six different ways. Forty-three studies used a questionnaire, 30 a multi-item scale and 13 single or custom items. Ten studies identified AI reliance from interviews or written reflections (qualitative themes). Six recorded it as behaviour, from task logs, screen recordings or eye tracking. Six manipulated or instructed AI use in an experiment, and four measured only how often participants used AI. Critical thinking and related thinking skills were measured with a self-report scale in 22 studies, with a perceived-effect item or open-ended answer in 20, and with a self-reported measure of another thinking skill (cognitive load, metacognition, mental effort or problem-solving appraisal) in 9. Eight studies used qualitative themes, six task performance or behaviour, and four a performance test or rubric (Figure 3).

Both AI reliance and the outcome are self-reported in most studies. Forty-five of the 69 pair a self-reported measure of AI reliance with a self-reported outcome. Only 10 outcome measures are based on performance (6 tasks and 4 tests), and only 8 studies pair a behavioural or manipulated measure of AI reliance with a task or test outcome.

**Figure 3. How AI reliance and critical thinking and related thinking skills were measured (number of studies).**

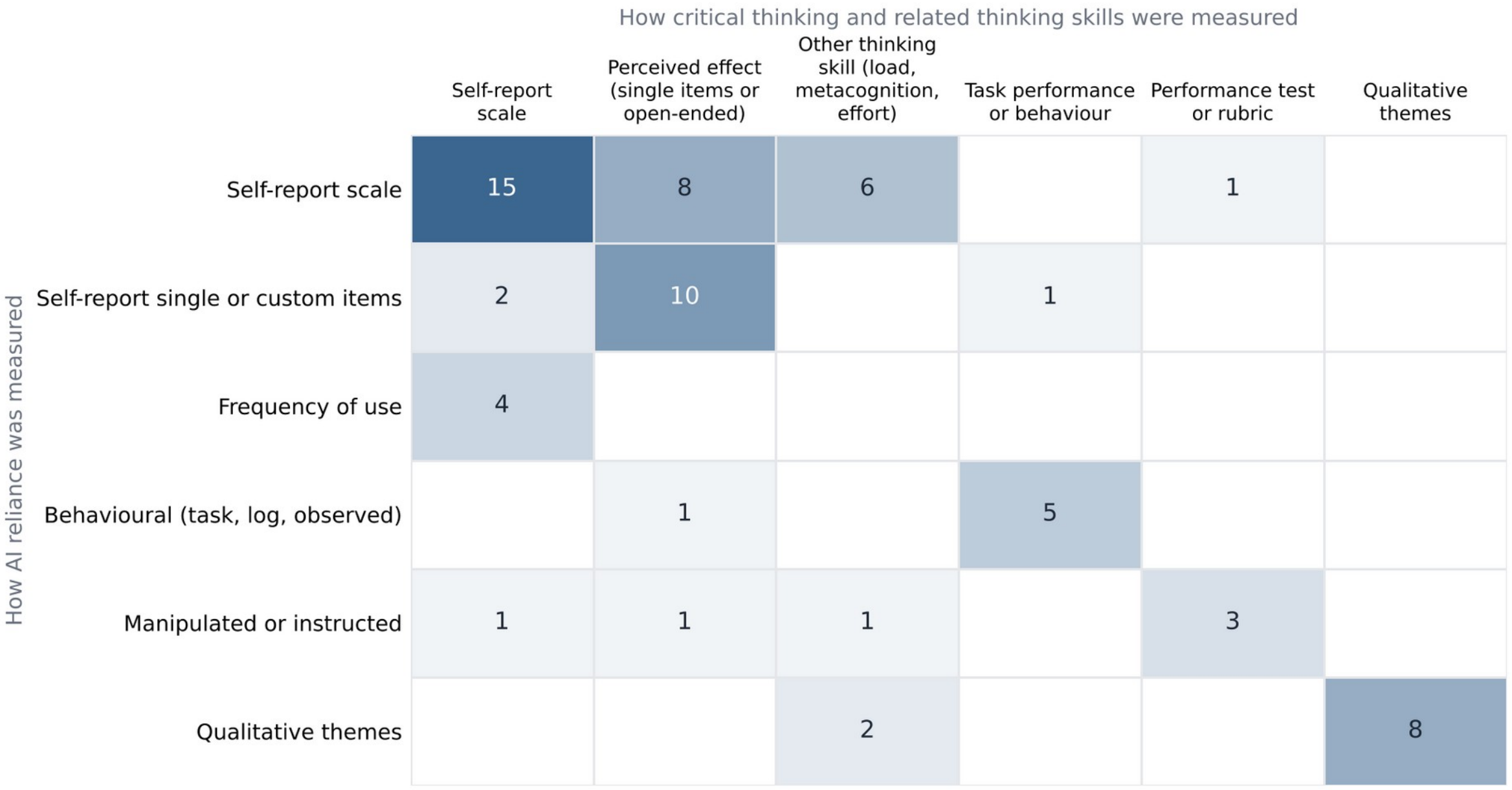

Table 5 lists the questionnaires used in the 43 studies that measured AI reliance by self-report. For each study it gives the term the study uses for AI reliance, the instrument and where it comes from, the number of items, and whether the study reports its items. The rows are grouped by term, namely AI dependence (22 studies), AI reliance (14), over-reliance or excessive reliance (2), AI use (4), and trust and verification (1).

**Table 5. Questionnaires used to measure AI reliance**

| Source | Term used | Instrument and origin | Number of items | Items reported in the study |
| --- | --- | --- | --- | --- |
| Chandra and Effendi (2026) | AI chatbot dependency | Statements written for the study, negatively worded and reverse coded | Not reported | None |
| Cui and Zhang (2026) | AI dependence | Artificial Intelligence Dependence Questionnaire (Sun & Bi, 2025), with functional and emotional dependence | 12 | None |
| Frater and Mushininga (2025) | AI dependence | Likert and multiple-choice survey written for the study | Not reported | None |
| J. Tian and Zhang (2025) | AI dependence | Bergen Facebook Addiction Scale (Andreassen et al., 2012), reworded for AI following S. Zhang et al. (2024) | 6 | One example item |

| Source | Term used | Instrument and origin | Number of items | Items reported in the study |
| --- | --- | --- | --- | --- |
| Vereau Amaya et al. (2025) | AI dependence | AI Dependence Scale adapted from Kasneci et al. (2023) and Rasul et al. (2023) | Not reported | None |
| Acosta-Enriquez et al. (2025) | AI dependency | Academic Self-Efficacy and AI Dependency Assessment Scale (ASAIDAS), adapted from earlier attitude scales | 5 | All items |
| Alshehri et al. (2025) | AI dependency | One item in a survey written for the study | 1 | All items |
| Capinding and Dumayas (2024) | AI dependency | AI Dependency subscale of a questionnaire built with Filipino experts | 9 | None |
| Fernando et al. (2025) | AI dependency | 24-item instrument on academic skills written by the authors; dependency profiles derived from it | 24 | None |
| Jannah et al. (2026) | AI dependency | Questionnaire written for the study | Not reported | None |
| J. Tian and Zhang (2026) | AI dependency | Bergen Facebook Addiction Scale (Andreassen et al., 2012), reworded for AI | 6 | Two example items |
| Viet et al. (2026) | AI dependency | Items adapted from Acosta-Enriquez et al. (2025) | 5 | All items |
| Wang et al. (2026) | AI dependency | Artificial Intelligence Dependence Questionnaire (Sun & Bi, 2025; cited by the study under the authors' given names, Xuerui & Zhongzeng), with functional and emotional dependence | 12 | None in the article (supplementary file not checked) |
| Wijaya et al. (2024) | AI dependency | Questionnaire built from DSM-5 descriptions of compulsive behaviour; three criteria (feeling vulnerable, concern about relevance and performance, and seeking external validation) | Not reported | None |
| D. Zhang et al. (2025) | AI dependency | Items written for the study | 3 | None |
| H. Zhang and Jiang (2026) | AI dependency | Scale by Morales-García et al. (2024) | Not reported | None |
| M. Zhang et al. (2026) | Dependence on generative AI | Dependence Scale (X. Zhang et al., 2025) | 8 | None |
| S. Zhang et al. (2024) | AI dependency | Items from Andreassen et al. (2012) | 6 | One example item |
| Liu et al. (2026) | GenAI dependence | AI dependence scale by Z. Li et al. (2025), with functional and existential dependence | 18 | None |
| Angelo et al. (2025) | Generative AI dependency | Source not reported | 5 | None |

| Source | Term used | Instrument and origin | Number of items | Items reported in the study |
|---|---|---|---|---|
| Goh et al. (2025) | Generative AI dependency | Generative AI Dependency Scale, developed in the study from smartphone and social media dependency measures (Chen, 2015, as cited in Goh et al., 2025); three factors (cognitive preoccupation, negative consequences and withdrawal) | 11 in the final version (30 at the start) | All items |
| Kurniawan and Hendratno (2025) | Technology dependency | Source not reported | Not reported | None |
| Al Kaabi (2025) | AI reliance | Survey built for the study from the literature on AI dependency | 35 in the full survey | None |
| Amanda and Sutedja (2025) | AI reliance | Survey items in an extended technology acceptance model | Not reported | None |
| Çela et al. (2024) | AI reliance | Survey questions written for the study | Not reported | None |
| Elshafey (2025) | AI reliance | Survey questions written for the study | 2 (typical approach to AI use; checking AI outputs) | All items |
| Jayasuriya et al. (2025) | AI reliance | Survey with Likert and ranking questions written for the study | Not reported | None |
| Lin (2026) | AI reliance | AI reliance scale (Stojanov et al., 2024) | 13, of which 6 were removed in the analysis | All items |
| Sabqat et al. (2025) | AI reliance | Likert statements written for the study, summed into a composite score | Not reported | None in the article (supplementary file not checked) |
| X. Zhang and Zhang (2026) | AI reliance | Scale with four types of use (reflective, cautious, reckless and collaborative) | Not reported | None |
| Olugboyega et al. (2026) | AI reliance (AI adoption) | Survey of AI adoption across six work domains | Not reported | None |
| Huang and Wu (2025) | GenAI reliance | Scale adapted from Zunaidah et al. (2023) | 5 | All items |
| Hossain (2026) | LLM reliance | Items written for the study, covering four reliance types adapted from earlier scales (Bandura, 1997; Schraw & Dennison, 1994) | 20 | None |
| Ayasrah et al. (2026) | Maladaptive AI reliance | EFB-LDS-AI, a 35-item scale of AI-related learning difficulties developed in the study, with six subscales | 35 | All items |
| Hou et al. (2025) | Reliance behaviours | Reliance Behaviour Scale developed by the same team; four types of use (reflective, cautious, thoughtless and collaborative) | 16 | Example items (one per type) |
| Elzeky et al. (2026) | Reliance on ChatGPT | Reliance on ChatGPT scale; four domains, namely dependency in task performance (13 items), concerns and ethics (10), social influence (3), and privacy and security (3) | 29 | None |
| Szmyd and Mitera (2024) | Excessive reliance | Survey question | 1 | None |

| Source | Term used | Instrument and origin | Number of items | Items reported in the study |
| --- | --- | --- | --- | --- |
| Abubakar et al. (2025) | Over-reliance | One dimension of a questionnaire built for the study (drawing on Aghaee et al., 2024; Z. Zhang, 2024) | 6 | All items |
| Haider (2026) | AI use | Survey of how often AI is used at each stage of the design process, written for the thesis | Not reported | None |
| Si et al. (2026) | Depth of AI use | Items written for the study | 5 | All items |
| Fan et al. (2026) | In-class AI use | Four-item perception scale built from Gerlich (2025) and Miranda et al. (2025) | 4 | All items |
| Arce (2026) | Type of AI use (scaffolded versus crutch) | Likert items written for the study | Not reported | None |
| Sebastian et al. (2026) | Trust and verification | Single items written for the study | 1 each | None in the article (supplementary file not checked) |

Note. "Not reported" and "None" mean that the information does not appear in the article, including its appendices; supplementary files published separately were not checked. Item contents are listed in Appendix A (Tables A1 and A2).

Table 5 shows that questionnaires for AI reliance are rarely shared. Only three instruments appear in more than one study. They are the six-item adaptation of the Bergen Facebook Addiction Scale (J. Tian & Zhang, 2025, 2026; S. Zhang et al., 2024), the 12-item Artificial Intelligence Dependence Questionnaire with functional and emotional dimensions (Cui & Zhang, 2026; Wang et al., 2026), cited in one of the two studies under the authors' given names, and the five items of Acosta-Enriquez and colleagues (Acosta-Enriquez et al., 2025; Viet et al., 2026). At least 15 studies wrote their own items without naming a source, and 5 studies do not report where their items came from. Four studies measured AI reliance with one or two single questions (Alshehri et al., 2025; Elshafey, 2025; Sebastian et al., 2026; Szmyd & Mitera, 2024). Among the multi-item scales, the number of items ranges from 3 (D. Zhang et al., 2025) to 29 (Elzeky et al., 2026).

The questionnaires also measure different things. Eight measure symptoms of addiction or compulsive use, such as failed attempts to cut down AI use or discomfort when AI is not available (Acosta-Enriquez et al., 2025; Goh et al., 2025; J. Tian & Zhang, 2025, 2026; Viet et al., 2026; Wijaya et al., 2024; H. Zhang & Jiang, 2026; S. Zhang et al., 2024). Five measure the type or pattern of AI use, such as reading AI output critically versus copying it (Arce, 2026; Hossain, 2026; Hou et al., 2025; Si et al., 2026; X. Zhang & Zhang, 2026). Most of the others measure how much a person depends on AI to complete tasks (Cui & Zhang, 2026; Elzeky et al., 2026; Huang & Wu, 2025; Lin, 2026; Liu et al., 2026; Wang et al., 2026; D. Zhang et al., 2025; M. Zhang et al., 2026).

Only 15 of the 43 studies report the items they used. Of these, 11 report all items and 4 report one or more example items. The other 28 report no items in the article. Appendix A lists the reported items, first grouped by content (Table A1) and then study by study (Table A2). After items with the same content are merged, the reported items fall into 14 groups. Ten of the groups appear in more than one study. The most widely shared are difficulty controlling or cutting down AI use and relying on AI instead of one's own knowledge or effort, each in five studies, followed by being unable to complete tasks without AI and accepting AI output without checking it, each in four studies. Five of the 14 groups describe addiction-type symptoms (A1, A3, A5, A6 and A9). One group (A7) describes AI use reducing the person's own thinking, which overlaps with critical thinking as an outcome.

### *3.4 Links examined in the reviewed studies (RQ3)*

To show which relationships the reviewed studies have examined, we organised them by the link each study tests, not by the term it uses (Table 6, Figure 4). This review maps which links have been examined and how; it does not synthesise the size or direction of the effects.

# Table 6. Links examined in the 69 reviewed studies

| Link | Number of studies | What was examined | Studies |
| --- | --- | --- | --- |
| AI reliance to critical thinking or problem solving, tested statistically | 22 (21 independent samples) | Correlation, regression or structural models linking a measure of AI reliance to critical thinking or problem solving | Abubakar et al. (2025); Acosta-Enriquez et al. (2025); Angelo et al. (2025); Çela et al. (2024); Chandra and Effendi (2026); Cui and Zhang (2026); Elzeky et al. (2026); Fernando et al. (2025); Gerlich (2025); Goh et al. (2025); Gunathilake et al. (2026); Hossain (2026); Kurniawan and Hendratno (2025); Liu et al. (2026); Sqalli (2025); J. Tian and Zhang (2025); J. Tian and Zhang (2026); Vereau Amaya et al. (2025); Wang et al. (2026); Wijaya et al. (2024); D. Zhang et al. (2025); H. Zhang and Jiang (2026) |
| Frequency of AI use to critical thinking | 6 | How often people use AI, rather than how much they rely on it, linked to critical thinking | Alshehri et al. (2025); Arce (2026); Choudhuri et al. (2026); Olugboyega et al. (2026); Yavich (2025); Yurt and Kuşci (2026) |
| Perceived or descriptive effect of AI reliance on critical thinking | 10 | Respondents' views of how AI reliance affects their thinking, without a test of association | Al Kaabi (2025); Capinding and Dumayas (2024); Elshafey (2025); Frater and Mushininga (2025); Haider (2026); Huang and Wu (2025); Jayasuriya et al. (2025); Sebastian et al. (2026); Szmyd and Mitera (2024); S. Zhang et al. (2024) |
| Qualitative themes on AI reliance and thinking | 9 | Interview themes about thinking, effort and independence | Bani Hani et al. (2026); Budiyono et al. (2025); Caling et al. (2025); Cansino et al. (2026); Farhat (2026); Y. He et al. (2025); Ndabeni and Matiso (2025); Octaberlina et al. (2024); Pachava et al. (2026) |
| AI reliance to other self-reported thinking skills | 6 | Cognitive load, metacognition, laziness, problem-solving appraisal, cognitive relief | Alshehri et al. (2025); Fan et al. (2026); Sabqat et al. (2025); Wang et al. (2026); Yurt and Kuşci (2026); H. Zhang and Jiang (2026) |
| AI reliance to behavioural or performance outcomes | 6 | Decision accuracy, task performance, mental effort | Balalojanan et al. (2026); G. He et al. (2024); Jain et al. (2026); Jeon et al. (2025); Sivapragasam et al. (2026); S. Tian et al. (2025) |

| Link | Number of studies | What was examined | Studies |
| --- | --- | --- | --- |
| Predictors of AI reliance | 11 | Trust, self-efficacy, anxiety, perceived help | Acosta-Enriquez et al. (2025); Amanda and Sutedja (2025); Angelo et al. (2025); Choudhuri et al. (2026); Gunathilake et al. (2026); Hou et al. (2025); Lin (2026); Liu et al. (2026); Sebastian et al. (2026); M. Zhang et al. (2026); S. Zhang et al. (2024) |
| Critical thinking as a predictor of AI reliance | 4 | The reverse direction, from critical thinking to AI reliance | Amanda and Sutedja (2025); Angelo et al. (2025); Hou et al. (2025); Lin (2026) |
| Variables tested as part of the link (variables that carry the effect, called mediators, or change its strength, called moderators) | 10 | Variables such as cognitive fatigue, metacognition, epistemic laziness, AI literacy and self-efficacy | Acosta-Enriquez et al. (2025); Cui and Zhang (2026); Fan et al. (2026); Gerlich (2025); Gunathilake et al. (2026); Revesai (2025); J. Tian and Zhang (2025); Wang et al. (2026); Yurt and Kuşci (2026); X. Zhang and Zhang (2026) |
| Interventions or manipulations of AI reliance | 10 | Training, guidance or task designs intended to change how people rely on AI | Hajihasankhansary and Gilanlioglu (2025); G. He et al. (2024); Hou et al. (2026); Jain et al. (2026); Jeon et al. (2025); LeBane (2026); S. Tian et al. (2025); Yavich (2025); Yu and Peng (2025); X. Zhang and Zhang (2026) |
| Studies that measured the outcome before and after an intervention | 4 | The same outcome measured before and after the intervention, so that change can be observed | Hajihasankhansary and Gilanlioglu (2025); Hou et al. (2026); S. Tian et al. (2025); Yavich (2025) |

Note. A study can appear in more than one row. Two studies report the same sample of 469 mathematics teachers (Wijaya et al., 2024; D. Zhang et al., 2025), so the first row counts 21 independent samples.

**Figure 4. Number of studies per link examined.**

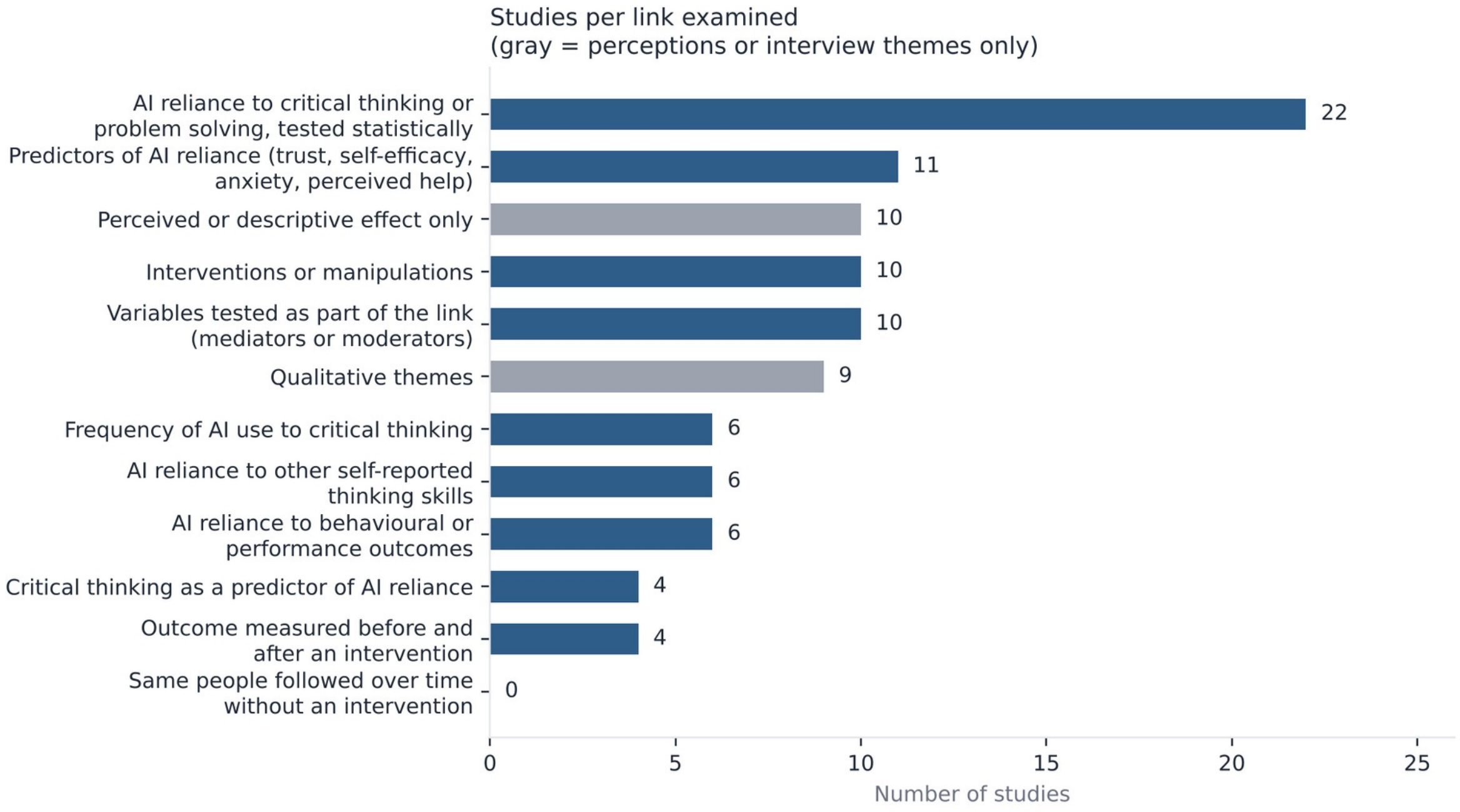

Table 6 shows that the most frequently examined link runs from AI reliance to critical thinking or problem solving, tested statistically in 22 studies. All of these studies are cross-sectional except one, which records behaviour with eye tracking (Sqalli, 2025), and 20 of the 22 use self-report for both AI reliance and critical thinking. The two exceptions are a study that measures critical thinking with a test (Vereau Amaya et al., 2025) and the eye-tracking study.

The other rows show how thinly the remaining links are covered. Six studies link how often people use AI to critical thinking. Frequency of use is a different construct from AI reliance, so these studies are kept apart. Ten studies report only respondents' perceptions of how AI reliance affects their thinking, and nine report interview themes about thinking, effort and independence. These 19 studies describe how people see their own AI use; they do not test an association. Six studies relate AI reliance to other self-reported thinking skills, usually one study per skill, and six relate it to behavioural or performance outcomes, mostly in small experiments.

Eleven studies examine what predicts AI reliance, such as trust, self-efficacy, anxiety and perceived help, and each tests its own set of predictors with its own measures. Only four studies examine the reverse direction, with critical thinking as a predictor of AI reliance. Ten studies test variables that carry the link (mediators) or change its strength (moderators), such as cognitive fatigue, metacognition, epistemic laziness, AI literacy and self-efficacy; each of these variables is tested in only one or two studies. Ten studies change AI reliance through an intervention or manipulation, and only four of these measure the outcome before and after (Hajihasankhansary & Gilanlioglu, 2025; Hou et al., 2026; S. Tian et al., 2025; Yavich, 2025). No study follows AI reliance and critical thinking in the same people over time without an intervention.

### *3.5 Tested and assumed links (RQ3)*

Taken together, Sections 3.1 to 3.4 show that one link has been examined repeatedly and the others only rarely (Table 7). The link from AI reliance to critical thinking has been tested in 21 independent samples, but almost always with self-report for both and a cross-sectional design. The link from AI reliance to behavioural or performance outcomes has been tested in only six studies, most of them small experiments, and the reverse direction, from critical thinking to AI reliance, in only four.

**Table 7. Tested and assumed links**

| Link | Evidence in the 69 reviewed studies | Status |
| --- | --- | --- |
| AI reliance to critical thinking | 22 studies, 21 independent samples; mostly cross-sectional and self-reported | Tested repeatedly |
| AI reliance to behavioural or performance outcomes | 6 studies, mostly small experiments | Tested rarely |
| Critical thinking as a predictor of AI reliance | 4 studies | Tested rarely |

Table 7 summarises this map. Of the three links, only the first has been tested in more than a handful of studies, and even that link rests on cross-sectional, self-reported data.

# 4. Discussion

This review set out to compare how AI reliance is named, defined and measured in studies of critical thinking, and to map which links between AI reliance and critical thinking have been examined. Starting from 1,793 records in nine databases, we coded 69 studies on their terminology, definitions, measures and the links they examined. The closest prior review, by Noorbehbahani and Oyibo (2026), covered studies published up to April 2025, proposed its own definitions for a set of related terms, and focused on studies that investigated negative effects. Our review includes studies published up to 2026, takes its definitions from the primary studies rather than proposing them, and keeps studies that found no harm or a benefit. Three findings stand out. First, the literature describes AI reliance with several different terms and defines the same term in opposite ways. Second, AI reliance is measured mostly with questionnaires that are rarely shared and seldom reported in full. Third, one link, from AI reliance to critical thinking, has been tested many times, while the explanations for that link have barely been tested. Table 8 turns these findings into recommendations for future studies, and the following sections discuss each in turn.

**Table 8. Findings and recommendations for future studies of AI reliance and critical thinking**

| Area | What this review found | Recommendations for future studies |
| --- | --- | --- |
| Terminology | AI dependence and AI reliance are the most common terms; AI use is also studied in place of AI reliance | State which concept is measured and use one term for it consistently. Do not treat frequency of AI use as interchangeable with AI reliance. |
| Definitions | More than half of the studies give no definition; the same term is defined as harmful in some studies and neutral in others; some definitions already contain the outcome | Define AI reliance neutrally and treat over-reliance as a separate, explicitly defined state. Keep the expected consequences, such as reduced critical thinking, out of the definition. |
| Measurement | Most studies use self-report for both AI reliance and the outcome; few questionnaires are shared; most studies do not report their items; several scales come from addiction research | Report every item. Avoid items that restate the outcome. Combine self-report with behavioural indicators, such as how often people accept, check or change AI output. |

| Area | What this review found | Recommendations for future studies |
| --- | --- | --- |
| Links examined | AI reliance to critical thinking is tested repeatedly, almost always cross-sectionally; the reverse direction and change over time are almost untested | Use designs that can establish direction, such as repeated measurement of the same people over time. |
| Explanations | The explanations proposed for the link are rarely tested | Test the proposed explanations directly, with measures of the processes they describe, such as uncritical acceptance of AI output. |

## *4.1 AI reliance is not the same as over-reliance*

The clearest pattern in the definitions is that two incompatible ideas share the same words. In some studies, AI dependence means compulsive or excessive use; in others, it means simply the extent to which a person relies on AI. This split follows the two traditions described in Sections 1.1.2 and 1.1.3. Definitions that build in excess tend to come from research on addiction and technology dependence, and neutral definitions tend to come from research on how people work with automated and AI systems.

This distinction matters for research on critical thinking. In five of the reviewed studies, the definition itself says that AI reliance replaces or reduces the person's own thinking (Section 3.2), so a negative link with critical thinking is partly true by definition, and these studies cannot show whether reliance as such is harmful. The calibration view set out in Section 1.1.6 offers a way out, because it separates how much a person relies on AI from whether that reliance is appropriate for the task. We therefore encourage researchers to define AI reliance neutrally, as the extent and way in which a person relies on AI to carry out tasks, and to define over-reliance separately and explicitly, as reliance that exceeds what the task and the person's own goals justify.

## *4.2 Related concepts should be measured as related, not as identical*

The terminology also shows that several studies use related concepts, such as cognitive offloading and frequency of AI use, as stand-ins for AI reliance. As Section 1.1.6 explained, these concepts are related to AI reliance but not identical to it. Treating them as interchangeable makes it impossible to tell whether studies that appear to disagree are in fact measuring different things. Researchers should state which concept they measure, use one term for it throughout, and measure related concepts separately when they want to relate them.

Automation bias deserves particular attention. Although it offers the most direct account of how reliance could weaken critical thinking (Section 1.1.5), it is not a main construct in any of the reviewed studies. Research on AI reliance and critical thinking has so far borrowed the vocabulary of offloading and dependence but not the concepts and methods that human factors research developed to study uncritical acceptance of automated advice.

### *4.3 Measurement limits what the evidence can show*

The measurement findings raise three concerns. First, most studies measure both AI reliance and the outcome by self-report, usually in the same questionnaire and at the same time. This design is open to common method variance, in which shared response tendencies inflate or distort the observed relationships between constructs (Podsakoff et al., 2003). Second, some questionnaires contain items that describe reduced thinking, such as AI use lowering one's own analysis or problem solving. When such items measure reliance and a similar scale measures critical thinking, part of the association reflects overlapping content rather than a relationship between two constructs. Third, several widely used scales were adapted from addiction research. They capture failed attempts to cut down, discomfort without AI and needing more use over time, which describe compulsive use rather than reliance on AI for thinking. Studies using these scales may be answering a different question from studies using scales of how people read, check or copy AI output.

The low rate of item reporting compounds these problems, because readers cannot judge what a scale measured if its items are not available. The item groups in Appendix A offer a starting point for shared measurement. They show which item contents recur across studies and which are unique to one study. We encourage researchers to report all items, to remove items that restate the outcome, to distinguish compulsive use from reliance on AI for tasks, and to add behavioural indicators wherever the setting allows, such as logs of how often people accept, verify or revise AI output.

### *4.4 The link map shows what is known and what is assumed*

The map of links shows an uneven literature. One link, from AI reliance to critical thinking or problem solving, has been tested in many studies. Almost all of them are cross-sectional, so they cannot show whether reliance lowers critical thinking or whether people with weaker critical thinking rely more on AI. Only a few studies test critical thinking as a predictor of AI reliance, so this reverse direction remains largely unexamined and deserves the same attention as the more common one.

The explanations offered for the link are the least tested part of the map. Cognitive offloading is often invoked to explain a link between AI reliance and critical thinking, yet only a handful of studies test offloading as a mediator, and automation bias is never tested. The field has therefore largely assumed a chain in which reliance leads to offloading, offloading reduces effortful thinking, and reduced effort weakens critical thinking. Each step of this chain is plausible, but the chain as a whole has not been examined. Researchers should treat it as a set of hypotheses to test rather than as an established account.

# 5. Future research opportunities

The findings point to four areas for future research, namely designs that can establish direction and change over time, direct tests of the proposed explanations, research on appropriate reliance, and the development of shared measures.

## *5.1 Direction and change over time*

No reviewed study follows AI reliance and critical thinking in the same people over time without an intervention. Research is needed that measures both repeatedly, so that their relationship can be examined in both directions. For example, researchers could follow a group of people over several months, measuring AI reliance with both a questionnaire and platform logs and critical thinking with a performance test at three points, and test whether earlier reliance predicts later critical thinking, earlier critical thinking predicts later reliance, or both.

## *5.2 Testing the proposed explanations*

Cognitive offloading and automation bias are two explanations frequently invoked in this literature, and both can be tested directly. Research is needed that measures them as separate constructs and examines whether they carry the link between AI reliance and critical thinking. For example, an experiment could give participants an analysis task supported by an AI assistant whose output contains planted errors, vary whether participants are prompted to verify the output, and measure how many errors they accept, how much of the work they hand to the AI, and the quality of their reasoning on a follow-up task completed without AI.

## *5.3 Appropriate reliance*

Research on appropriate reliance has focused on decision accuracy, while research on critical thinking has focused on dependence. Bringing the two together would allow studies to ask not only how much people rely on AI but whether they rely on it appropriately. Research is needed on what appropriate reliance means when the goal is to build or keep one's own thinking skills rather than to reach a correct answer. For example, researchers could compare people who use AI for the same task but differ in whether they rely on it for routine parts of the task or for its core reasoning, and examine how each pattern relates to later performance on similar tasks without AI.

### *5.4 Shared measures of AI reliance*

The fragmentation of measures is itself an obstacle to cumulative research. Research is needed to develop and validate an instrument that measures AI reliance neutrally and separates its main facets, namely how much a person relies on AI, the way they use its output, and compulsive use. For example, researchers could draw candidate items from the item groups in Appendix A, remove items that restate cognitive outcomes, test the factor structure in several samples, and examine how the facets relate to behavioural indicators of reliance.

### *5.5 Limitations*

Like all reviews, this one has limitations. First, the search required terms for AI reliance in addition to terms for AI and critical thinking, and it covered titles, abstracts and keywords. Studies that examined AI use without using any reliance term may therefore have been missed, as may studies published in languages other than English and the 21 reports we could not retrieve. This restriction was deliberate, because the review is about AI reliance, but future reviews could widen the search to related concepts.

Second, this review maps which links have been examined; it does not synthesise the direction or size of the effects. It therefore cannot answer whether AI reliance harms critical thinking, a question that requires a quantitative synthesis of the tested associations. Finally, the reviewed studies were published between 2024 and 2026, most sampled students, and most used cross-sectional designs. The map describes a young literature, and any causal reading of its findings is limited by the designs of the original studies.

### *5.6 Practical implications*

The findings also carry implications beyond research. Those who assess or discuss AI use can focus on how people use AI, for example whether they check, question and revise its output, rather than on how much they use it. Organisations that survey people about AI dependence should check what their questionnaires measure, because scales adapted from addiction research describe compulsive use rather than reliance on AI for tasks. Designers of AI tools can support appropriate reliance by building in prompts to verify output and by making it easy for users to see and revise what the AI has done. Transparency alone is not enough. Explanations can increase complacent behaviour (Harbarth et al., 2025) and do not by themselves restore trust after an error, so designs should aim for trust that matches what the system can do rather than for as much trust as possible (Ouyang et al., 2026).

## 6. Conclusion

Research on AI reliance and critical thinking has grown quickly, but its concepts have not kept pace with its volume. This review compared how 69 studies name, define and measure AI reliance, and which links between AI reliance and critical thinking they examine. It shows that the same idea is studied under several names, chiefly AI dependence and AI reliance, that the same term is defined as harmful in some studies and as neutral in others, and that AI reliance is measured mostly with self-report questionnaires that are rarely shared and seldom reported in full. It also shows that one link, from AI reliance to critical thinking, has been tested many times, while the reverse direction, change over time and the explanations offered for the link remain largely untested.

The review contributes a taxonomy of the terms, definitions and measures used for AI reliance, an item-level inventory of the questionnaires, and a map that separates tested from assumed links. Together, these point to a path for the field. Researchers should define AI reliance neutrally and over-reliance separately, report and share measures, add behavioural indicators to self-report, and use designs that can establish direction. Whether, when and for whom AI reliance weakens critical thinking remains an open question. Answering it will require the field first to agree on what it is measuring, and the taxonomy offered here is intended as a step toward that agreement.

## Declarations

**Ethics statement:** This review analysed published studies and collected no data from human participants, so ethics approval was not required.

**Author contributions:** Conceptualization, S.B. and P.O.; methodology, P.O., S.B. and S.N.; software, S.B. and P.O.; validation, S.B. and S.N.; formal analysis, S.N. and S.B.; investigation, S.B.; writing (original draft preparation), S.B. and S.N.; writing (review and editing), S.B., S.N. and P.O.; visualization, S.B.; supervision, S.N. All authors have read and agreed to the published version of the manuscript.

**Disclosure statement:** The authors report there are no competing interests to declare.

**Funding:** The authors received no specific funding for this work.

**Declaration of generative AI use:** During the preparation of this work, the authors used Claude Sonnet 5.5 (Anthropic) to assist with writing. After using this tool, the authors reviewed and edited the content as needed and take full responsibility for the content of the publication.

**Data availability statement:** This review analysed published studies, all of which are cited in the reference list. The main information extracted from each study is reported in the article's tables and appendices.

# Appendix A. Items used to measure AI reliance in the reviewed studies

Fifteen of the 43 questionnaire studies report some or all of their items. Table A1 merges items with the same content into groups, and Table A2 lists the reported items study by study. Table A1 describes item content in our own words. Table A2 gives each item in the exact wording published in the study, at the location shown in the table.

## Table A1. Reported items grouped by content

| Group | Item content (paraphrased) | Studies | Number of studies |
| --- | --- | --- | --- |
| A1 | Difficulty controlling or cutting down one's AI use (for example, trying to reduce AI use without success, or finding it hard to control the time spent on AI) | Acosta-Enriquez et al. (2025); J. Tian and Zhang (2025); J. Tian and Zhang (2026); Viet et al. (2026); S. Zhang et al. (2024) | 5 |
| A2 | Relying on AI to do one's work instead of one's own knowledge or effort (for example, being overly reliant on AI for assignments, or depending on AI for a task one would otherwise do by hand) | Abubakar et al. (2025); Acosta-Enriquez et al. (2025); Alshehri et al. (2025); Fan et al. (2026); Viet et al. (2026) | 5 |
| A3 | Being unable to complete academic tasks or work without AI | Acosta-Enriquez et al. (2025); Goh et al. (2025); Huang and Wu (2025); Viet et al. (2026) | 4 |
| A4 | Accepting AI output without checking it, or how often one checks or questions AI output | Abubakar et al. (2025); Ayasrah et al. (2026); Elshafey (2025); Hou et al. (2025) | 4 |
| A5 | Needing or wanting to use AI more and more over time (for example, to keep up academic performance or to get the same benefit) | Acosta-Enriquez et al. (2025); J. Tian and Zhang (2026); Viet et al. (2026) | 3 |
| A6 | Worry, unease or irritation when AI is not available | Acosta-Enriquez et al. (2025); Goh et al. (2025); Viet et al. (2026) | 3 |
| A7 | AI use reducing one's own thinking, such as deep thinking, critical thinking, independent problem solving, motivation to analyse, or trying one's own solutions | Abubakar et al. (2025); Ayasrah et al. (2026); Fan et al. (2026) | 3 |
| A8 | Ways of working with AI output, such as reading it critically, refining prompts over several rounds, assigning the AI roles, combining tools, modifying output with peers, or one's typical approach to AI use | Elshafey (2025); Hou et al. (2025); Si et al. (2026) | 3 |
| A9 | Lower confidence in one's own ability without AI | Goh et al. (2025); Huang and Wu (2025) | 2 |
| A10 | Letting AI produce the work, such as copying AI output into one's solution or having AI write assignments | Hou et al. (2025); Lin (2026) | 2 |
| A11 | Complexity of the tasks handed to AI, from simple questions and translation to multi-step reasoning | Si et al. (2026) | 1 |

| Group | Item content (paraphrased) | Studies | Number of studies |
| --- | --- | --- | --- |
| A12 | Using AI for specific study tasks, such as finding answers, drafting or editing assignments, understanding or summarising texts, coding, feedback, practice questions, study plans or generating ideas | Lin (2026) | 1 |
| A13 | Importance of AI in daily life and study, such as counting on it, seeing it as essential, or being willing to pay for premium features | Huang and Wu (2025) | 1 |
| A14 | Taking shortcuts in learning when AI offers an easy answer | Ayasrah et al. (2026) | 1 |

Note. Viet et al. (2026) and Acosta-Enriquez et al. (2025) use the same five items.

## Table A2. Reported items by study

| Source | Instrument | Items | Where the items appear in the study |
| --- | --- | --- | --- |
| Acosta-Enriquez et al. (2025) | ASAIDAS, AI dependency subscale (5 items) | 1. I feel anxious when I cannot use AI tools for my academic tasks<br>2. I rely excessively on AI to complete my academic assignments<br>3. I have difficulty performing academic tasks without AI support<br>4. I feel the need to use AI with increasing frequency to maintain my academic performance<br>5. I find it difficult to control the time I spend using AI tools | Table 2 (items AID1 to AID5) |
| Viet et al. (2026) | Items adapted from Acosta-Enriquez et al. (2025) (5 items) | 1. Are you worried about not being able to use AI for your academic tasks?<br>2. Do you find it difficult to control the amount of time you spend using AI?<br>3. Are you overly reliant on AI to complete your academic assignments?<br>4. Do you struggle to complete academic tasks without AI support?<br>5. Do you feel the need to use AI more and more frequently to maintain your academic performance? | Item table (items AID1 to AID5) |

| Source | Instrument | Items | Where the items appear in the study |
|---|---|---|---|
| Goh et al. (2025) | Generative AI Dependency Scale (11 items, three factors) | Cognitive preoccupation:<br>1. My decisions are often influenced by generative AI.<br>2. I feel an urge to use generative AI, even when it may not be necessary.<br>3. I look forward to using generative AI, even if it is unrelated to the task at hand.<br>Negative consequences:<br>4. My use of generative AI has caused concerns for me.<br>5. I have trouble completing work or other responsibilities without generative AI.<br>6. I feel less confident in my abilities without generative AI.<br>7. My use of generative AI has negatively affected my problem-solving skills or efficiency.<br>Withdrawal:<br>8. I experience restlessness if I am unable to use generative AI.<br>9. I feel unsettled or distracted when I cannot use generative AI.<br>10. I feel a sense of disconnection when I cannot access generative AI.<br>11. I get frustrated or irritable when I am unable to use generative AI. | Table 1 (final items) |
| Abubakar et al. (2025) | Over-reliance dimension of a questionnaire built for the study (6 items) | 1. I rely on AI tools for completing assignments rather than using my own knowledge.<br>2. AI-generated content reduces my engagement in critical thinking.<br>3. AI use in learning decreases my motivation to read and analyze study materials.<br>4. I frequently use AI-generated responses without verifying their accuracy.<br>5. AI assistance reduces my ability to independently solve academic problems.<br>6. My dependency on AI has negatively affected my problem-solving skills. | Table 1 |
| Huang and Wu (2025) | GenAI reliance scale adapted from Zunaidah et al. (2023) (5 items) | 1. I strongly count on the use of GenAI tools in my daily life and studies.<br>2. I doubt my learning ability whenever not using GenAI tools.<br>3. I cannot complete my assignments without the help of GenAI tools.<br>4. I am willing to pay in full to obtain premium features in GenAI tools.<br>5. I believe that GenAI tools are essential for my studies. | Appendix I |
| Fan et al. (2026) | Four-item perception scale (4 items) | 1. Using AI in the class hinders my ability to engage in deep thinking about the learning material.<br>2. Using AI in the class results in my acquisition of only superficial knowledge.<br>3. Using AI in the class leads me to consistently rely on AI-generated solutions.<br>4. Using AI in the class reduces my willingness to think and explore independently. | Appendix A |

| Source | Instrument | Items | Where the items appear in the study |
| --- | --- | --- | --- |
| Ayasrah et al. (2026) | EFB-LDS-AI (35 items, six factors) | Cognitive offloading in AI-based learning:<br>1. The more I use AI, the less I try to personally come up with new solutions for my assignments.<br>2. When AI provides a quick response to my requests, I pause to reflect on its reasoning (R).<br>3. Each time AI solves a problem; I make less effort to analyze the solution steps myself.<br>4. Continuous use of AI has made me feel like I'm gradually losing my problem-solving abilities.<br>5. When I rely on AI, I use traditional analytical methods less often to solve problems.<br>6. Receiving ready-made answers from AI has decreased my motivation to search for creative solutions.<br><br>Illusion of understanding:<br>7. AI gives me a sense of knowledge, but when I have to use my understanding, I realize it's superficial.<br>8. When I rely on AI for learning, in its absence, I feel unable to reconstruct information.<br>9. When AI provides an answer, I analyze other sources or logic behind the responses less often.<br>10. The knowledge I learn through AI is like footprints in sand; clear at the moment but fades after a while.<br>11. AI gives me unlimited access to knowledge, but I realize I haven't learned much without it.<br>12. When AI provides information, I less often ask myself whether I've actually learned or just accepted it.<br><br>AI-induced informational bias:<br>13. I often assume that the information provided by AI is accurate without needing to verify it.<br>14. I analyze information independently less frequently because of AI's speed.<br>15. I think about alternative viewpoints and interpretations when AI provides an answer (R).<br>16. The more I use AI, the less I seek out subtle differences in the information presented.<br>17. AI has made me analyze and review conflicting information less often.<br>18. Using AI has made me arrive at definitive conclusions faster without comparing various viewpoints.<br><br>Memory erosion due to AI reliance:<br>19. Since AI has become accessible, I make less effort to memorize information and refer directly to AI instead.<br>20. The presence of AI has diminished my appreciation for memorizing information, as I can always access it.<br>21. When AI isn't available, I struggle to retrieve information I've learned before.<br>22. I make less effort to retain details because I know I can always ask AI again.<br>23. If AI were no longer accessible, my learning might be affected.<br>24. Since AI became available, I process complex issues less often in my mind and rely more on its ready answers. | Table 2 |

| Source | Instrument | Items | Where the items appear in the study |
| --- | --- | --- | --- |
| | | AI-induced cognitive laziness:<br>25. I usually turn to AI for the answer before attempting it personally when faced with a challenge.<br>26. Even when AI solves a problem for me, I still try to learn it myself (R).<br>27. When AI can summarize an article for me, I'm less inclined to read the full text.<br>28. Using AI has made me rely less on complex reasoning to solve problems.<br>29. Since becoming dependent on AI, I process and combine new information less often, relying more on ready answers. | |
| | | Decline of critical thinking:<br>31. When AI can analyze information, I feel less of a need to conduct critical reasoning myself.<br>33. Since using AI, I'm less interested in solving multifaceted problems.<br>34. AI's quick responses have made me less patient and inclined to analyze complex issues deeply.<br>35. When AI provides an opinion, I seek out contradictions or weaknesses in it less frequently.<br>36. Despite AI, I still feel the need to learn reasoning methods (R).<br>37. Since I started using AI, I pay less attention to analyzing my mistakes and learning from them.<br>[(R) marks reverse-scored items. Items 30 and 32 were removed in the study.] | |
| Si et al. (2026) | Items written for the study (5 items) | 1. I use GAI mainly for simple Q&A and translation tasks [reverse-coded]<br>2. I use GAI for multi-step reasoning tasks, such as debugging code or synthesizing literature<br>3. I use multiple rounds of dialogue and refine my prompts to optimize GAI's answers<br>4. I assign GAI different roles (e.g., critic, mentor, brainstorming partner) to obtain diverse perspectives<br>5. I integrate multiple AI tools or combine them with other software to accomplish complex tasks | Method, measurement of variables |

| Source | Instrument | Items | Where the items appear in the study |
| --- | --- | --- | --- |
| Lin (2026) | AI reliance scale (Stojanov et al., 2024) (13 items) | Below are several activities. For each activity, please rate the extent to which you rely on AI to compete [*sic*] it<br>1. Find answers to specific questions related to my studies.<br>2. Drafting my written assignments.<br>3. Editing my written assignments.<br>4. Help with writing homework assignments.<br>5. Understanding complex concepts.<br>6. Summarising complex texts.<br>7. Obtaining feedback on my written assignments<br>8. Generating practice questions or quizzes for self-assessment in my studies<br>9. Creating study schedules or plans<br>10. Solving math problems<br>11. Coding or programming tasks.<br>12. Generating ideas for creative projects<br>13. Writing my assignments for me<br>[Items 7 to 10, 12 and 13 were removed in the analysis.] | Appendix item table and Results (removed items) |
| Elshafey (2025) | Survey questions written for the study (2 items) | 1. When using AI for learning, what is your typical approach?<br>2. How often do you check or verify AI outputs (by searching other sources or asking a teacher)? | Appendix A (survey questions 10 and 11) |
| Alshehri et al. (2025) | One item in a survey written for the study (1 item) | 1. When I need to finish a job, I would do by hand [*sic*] I depend on AI tools to complete it.<br>[Table 1 of the article words this item as "When I need to finish a job, I would do it by hand. I depend on AI tools to complete it."] | Appendix (survey questionnaire) |
| Hou et al. (2025) | Reliance Behaviour Scale (16 items; example items only) | Reflective use: I read Generative AI's output critically when the output was generated<br>Cautious use: I found Generative AI's output is not perfect<br>Thoughtless use: I copied the Generative AI's output as part of our solution<br>Collaborative use: My peer(s) helped me modify Generative AI's output | Method, measures |
| J. Tian and Zhang (2025) | Adapted Bergen Facebook Addiction Scale (6 items; example item only) | I have tried to reduce my use of ChatGPT but have not succeeded | Method, AI dependence scale |
| J. Tian and Zhang (2026) | Adapted Bergen Facebook Addiction Scale (6 items; example items only) | 1. I have tried to reduce my use of AI tools (e.g., ChatGPT) but failed<br>2. I feel an urge to use AI tools more and more | Method, AI dependency scale |
| S. Zhang et al. (2024) | Items from Andreassen et al. (2012) (6 items; example item only) | I tried to reduce the use of ChatGPT without success | Method, AI dependency |

Note. Items are given in the exact wording published in each study, listed in the order and grouping used by each study. Text in square brackets was added by us. Studies that report all of their items are listed first, followed by studies that report only example items.

# Appendix B. Search terms

The three groups of terms below were combined as Group A AND Group B AND Group C. Terms within each group were combined with OR. The same terms were used in all nine databases, with wildcard syntax adjusted to each database.

**Table B1. Search terms by group**

| Group | Terms |
| --- | --- |
| A. AI | "artificial intelligence" OR "AI" OR "generative AI" OR "GenAI" OR "GAI" OR "ChatGPT" OR "large language model" OR "LLM" OR "chatbot" OR "conversational AI" OR "AI tool*" OR "AI assistant*" OR "generative artificial intelligence" |
| B. Reliance | "dependence" OR "dependency" OR "reliance" OR "over-reliance" OR "overreliance" OR "over-dependence" OR "AI dependence" OR "AI dependency" |
| C. Critical thinking | "critical thinking" OR "critical think*" OR "higher-order thinking" OR "higher order thinking" OR "analytical thinking" OR "analytical reasoning" OR "reflective thinking" OR "independent thinking" OR "critical reasoning" OR "reasoning skill*" |

# Appendix C. Characteristics of the reviewed studies

Table C1 lists the 69 reviewed studies in alphabetical order. For each study it gives the participants, the sample size, the design and the term the study uses for AI reliance, and it shows how the study measured AI reliance and critical thinking or a related thinking skill, using the categories described in Section 2.4.

**Table C1. Characteristics of the 69 reviewed studies**

| Study | Participants | N | Design | Term for AI reliance | AI reliance measured by | Outcome measured by |
| --- | --- | --- | --- | --- | --- | --- |
| Abubakar et al. (2025) | Students | 226 | Survey | Over-reliance | Multi-item scale | Perceived-effect items |
| Acosta-Enriquez et al. (2025) | University students | 676 | Survey | Dependence | Multi-item scale | Self-report scale |
| Al Kaabi (2025) | Undergraduates | 400 | Survey | Reliance | Single or custom items | Perceived-effect items |
| Alshehri et al. (2025) | Undergraduates | 101 | Survey | Dependence, AI use | Single or custom items | Perceived-effect items |
| Amanda and Sutedja (2025) | High school and university students | 408 | Survey | Reliance | Multi-item scale | Self-report scale |
| Angelo et al. (2025) | University students | 445 | Survey | Dependence | Multi-item scale | Self-report scale |
| Arce (2026) | Senior high school STEM students | 554 | Survey and achievement test | AI use | Single or custom items | Task performance or behaviour |
| Ayasrah et al. (2026) | University students | 616 | Scale development | Reliance | Multi-item scale | Other thinking skill (self-report) |
| Balalojanan et al. (2026) | Computer science students | 80 | Observed programming task and interviews | Dependence | Behavioural record | Task performance or behaviour |
| Bani Hani et al. (2026) | University students | 49 reflections, 20 interviews | Written reflections and interviews | Reliance | Qualitative themes | Other thinking skill (self-report) |
| Budiyono et al. (2025) | Master's students | 15 | Interviews | Reliance | Qualitative themes | Qualitative themes |
| Caling et al. (2025) | Pre-service teachers | 10 | Interviews | Dependence | Qualitative themes | Qualitative themes |
| Cansino et al. (2026) | Medical students | 13 | Interviews and focus groups | Dependence, Reliance | Qualitative themes | Qualitative themes |
| Capinding and Dumayas (2024) | Higher education students | 194 | Survey | Dependence | Multi-item scale | Perceived-effect items |
| Çela et al. (2024) | Students | 53 | Survey | Reliance | Single or custom items | Perceived-effect items |
| Chandra and Effendi (2026) | Students | 150 | Survey | Dependence | Multi-item scale | Self-report scale |

| Study | Participants | N | Design | Term for AI reliance | AI reliance measured by | Outcome measured by |
| --- | --- | --- | --- | --- | --- | --- |
| Choudhuri et al. (2026) | STEM students | 299 | Survey | AI use | Frequency of use | Self-report scale |
| Cui and Zhang (2026) | Nursing interns | 517 | Survey | Dependence | Multi-item scale | Self-report scale |
| Elshafey (2025) | High school students | 217 | Survey | Reliance | Single or custom items | Perceived-effect items |
| Elzeky et al. (2026) | Nursing students | 633 | Survey | Reliance | Multi-item scale | Other thinking skill (self-report) |
| Fan et al. (2026) | University students | 287 | Survey | AI use | Multi-item scale | Other thinking skill (self-report) |
| Farhat (2026) | Regular ChatGPT users | 45 | Interviews | Over-reliance | Qualitative themes | Qualitative themes |
| Fernando et al. (2025) | College students | 651 | Survey | Dependence | Multi-item scale | Perceived-effect items |
| Frater and Mushininga (2025) | IT professionals | 55 | Survey | Dependence | Single or custom items | Perceived-effect items |
| Gerlich (2025) | Adults | 666 survey, 50 interviews | Survey and interviews | AI use | Frequency of use | Self-report scale |
| Goh et al. (2025) | University students | 1,333 in six studies | Scale development | Dependence | Multi-item scale | Self-report scale |
| Gunathilake et al. (2026) | Undergraduates | 379 | Survey | AI use | Frequency of use | Self-report scale |
| Haider (2026) | Design students | 176 survey, 11 interviews | Survey and interviews | AI use | Single or custom items | Perceived-effect items |
| Hajihasankhansary and Gilanlioglu (2025) | Graduate students | 107 | Intervention with pre-test, post-test and interviews | Dependence, Reliance | Manipulation or instruction | Performance test or rubric |
| G. He et al. (2024) | Online participants | 234 | Experiment | Reliance | Behavioural record | Task performance or behaviour |
| Y. He et al. (2025) | Doctoral students | 8 | Interviews | Dependence | Qualitative themes | Qualitative themes |
| Hossain (2026) | Undergraduates | 382 survey, 14 interviews | Survey and interviews | Reliance | Multi-item scale | Perceived-effect items |
| Hou et al. (2026) | University students | 226 | Intervention study | Reliance | Manipulation or instruction | Self-report scale |
| Hou et al. (2025) | Undergraduates | 808 | Survey | Reliance | Multi-item scale | Self-report scale |
| Huang and Wu (2025) | University students | 337 | Survey and interviews | Reliance | Multi-item scale | Perceived-effect items |
| Jain et al. (2026) | Adults | 120 | Experiment | AI use | Manipulation or instruction | Performance test or rubric |
| Jannah et al. (2026) | Undergraduates | 327 survey, 10 interviews | Survey and interviews | Dependence | Multi-item scale | Perceived-effect items |

| Study | Participants | N | Design | Term for AI reliance | AI reliance measured by | Outcome measured by |
| --- | --- | --- | --- | --- | --- | --- |
| Jayasuriya et al. (2025) | Agricultural students | 164 | Survey | Reliance | Single or custom items | Perceived-effect items |
| Jeon et al. (2025) | Non-experts labelling medical images | 28 | Experiment | Reliance, Over-reliance | Behavioural record | Task performance or behaviour |
| Kurniawan and Hendratno (2025) | Accounting students | 106 | Survey | Dependence | Multi-item scale | Self-report scale |
| LeBane (2026) | University students | 89 survey, 8 interviews | Action research | AI use | Manipulation or instruction | Perceived-effect items |
| Lin (2026) | Communication students | 327 | Survey | Reliance | Multi-item scale | Self-report scale |
| Liu et al. (2026) | Graduate students | 1,157 | Survey | Dependence | Multi-item scale | Self-report scale |
| Ndabeni and Matiso (2025) | Lecturers | 6 | Interviews | Reliance | Qualitative themes | Qualitative themes |
| Octaberlina et al. (2024) | Undergraduates | 7 | Interviews | Dependence | Qualitative themes | Qualitative themes |
| Olugboyega et al. (2026) | Construction project managers | 206 | Survey | Reliance | Single or custom items | Perceived-effect items |
| Pachava et al. (2026) | Undergraduates | 19 | Interviews | Over-reliance | Qualitative themes | Qualitative themes |
| Revesai (2025) | Undergraduates | 248 | Survey, interviews and usage tracking | Dependence, Addiction | Behavioural record | Perceived-effect items |
| Sabqat et al. (2025) | Medical students | 391 | Survey | Reliance | Multi-item scale | Other thinking skill (self-report) |
| Sebastian et al. (2026) | Young adults | 409 | Survey | Dependence | Single or custom items | Perceived-effect items |
| Si et al. (2026) | University students | 353 | Survey | AI use | Multi-item scale | Perceived-effect items |
| Sivapragasam et al. (2026) | Engineering students | 8 | Tests with and without AI | Dependence | Behavioural record | Task performance or behaviour |
| Sqalli (2025) | University students | 26 | Eye tracking, questionnaires and interviews | Reliance | Behavioural record | Task performance or behaviour |
| Szmyd and Mitera (2024) | University students | 190 | Survey | Over-reliance | Single or custom items | Perceived-effect items |
| J. Tian and Zhang (2025) | University students | 580 | Survey | Dependence | Multi-item scale | Self-report scale |
| J. Tian and Zhang (2026) | University students | 698 | Survey | Dependence | Multi-item scale | Self-report scale |
| S. Tian et al. (2025) | Translation postgraduates | 30 | Quasi-experiment | AI use | Manipulation or instruction | Other thinking skill (self-report) |
| Vereau Amaya et al. (2025) | First-semester university students | 200 | Survey and test | Dependence | Multi-item scale | Performance test or rubric |
| Viet et al. (2026) | Students | 1,580 | Survey (data article) | Dependence | Single or custom items | Self-report scale |

| Study | Participants | N | Design | Term for AI reliance | AI reliance measured by | Outcome measured by |
|---|---|---|---|---|---|---|
| Wang et al. (2026) | Nursing students | 895 | Survey | Dependence | Multi-item scale | Other thinking skill (self-report) |
| Wijaya et al. (2024) | Mathematics teachers | 469 | Survey | Dependence | Multi-item scale | Self-report scale |
| Yavich (2025) | Instructors and students | 56 | AI-integrated and control courses | Dependence | Manipulation or instruction | Performance test or rubric |
| Yu and Peng (2025) | Vocational college students | 72 logs, 4 cases | Analysis of reflection logs | Dependence | Qualitative themes | Other thinking skill (self-report) |
| Yurt and Kuşci (2026) | University students | 422 | Survey | AI use | Frequency of use | Self-report scale |
| D. Zhang et al. (2025) | Mathematics teachers, reported as pre-service | 469 | Survey | Dependence | Single or custom items | Self-report scale |
| H. Zhang and Jiang (2026) | University students | 951 | Survey | Dependence | Multi-item scale | Other thinking skill (self-report) |
| M. Zhang et al. (2026) | Adults | 502 | Survey | Dependence | Multi-item scale | Self-report scale |
| S. Zhang et al. (2024) | University students | 300 | Survey | Dependence, Addiction | Multi-item scale | Perceived-effect items |
| X. Zhang and Zhang (2026) | Pre-service preschool teachers | 120 | Quasi-experiment | Reliance | Multi-item scale | Self-report scale |

Note. N is the sample analysed in each study. Outcome is critical thinking or a related thinking skill. Terms are those listed in Table 3. Wijaya et al. (2024) and D. Zhang et al. (2025) report the same sample; D. Zhang et al. describe the participants as pre-service teachers.